\documentclass[%
amsfonts, amsmath, amssymb,
aps, 
prx, 
twocolumn, 
10pt, 
preprintnumbers, 
floats, 
altaffillsymbol, 
final, 
reprint, 
balancelastpage, 
flushbottom, 
noraggedfooter, 
showpacs, 
nobibnotes, 
nofootinbib, 
longbibliography, 
superscriptaddress,
]{revtex4-2}
\usepackage{Preamble}
\usepackage{caption}
\usepackage{soul}
\usepackage{ragged2e} 

\usepackage{float}
\usepackage{graphicx}
\usepackage{mathrsfs}  
\usepackage{amsmath}
\usepackage{bm}
\usepackage{physics}
\usepackage{xcolor}
\definecolor{BLUE}{rgb}{0,0,1}

\usepackage{tikz}
\makeatletter
\renewcommand{\@makecaption}[2]{%
  \vskip\abovecaptionskip
  \begin{minipage}{\linewidth} 
  \small
  \parbox{\linewidth}{\justify #1. #2} 
  \end{minipage}
  \vskip\belowcaptionskip
}
\makeatother
\usepackage{placeins}
\usepackage{wrapfig}
\usepackage{hyperref}
\graphicspath{{../figures/}}
\newcommand{\MBH}{M_{\rm BH}}
\newcommand{\Mh}{M_{\rm halo}}
\newcommand{\chiloc}{\chi_{\rm loc}}
\newcommand{\dLR}{\delta_{\rm LR}}
\newcommand{\wref}{\omega_{\rm ref}}
\newcommand{\sect}[1]{\par\textit{#1}---}

\begin{document}

\title{Quasinormal modes of rotating
black holes in astrophysical dark-matter halos}

\author{Leif Lui}
\affiliation{The Hong Kong Institute for Astronomy and Astrophysics, the University of Hong Kong, Pokfulam, Hong Kong, China}
\affiliation{Beijing Institute of Mathematical Sciences and Applications, Beijing 101408, China}
\email[Corresponding author: ]{leiflui@connect.hku.hk}
\author{Adrian Ka-Wai Chung}
\affiliation{St John's College, Cambridge, CB2 1TP, United Kingdom}
\affiliation{DAMTP, Centre for Mathematical Sciences, University of Cambridge, Wilberforce Road, Cambridge CB3 0WA, United Kingdom}

\date{\today}

\begin{abstract}
We compute the gravitational quasinormal modes of rotating black holes in dark-matter halos by perturbing both the metric and the halo's fluid about numerical solutions to the full Einstein equations.
We find that most of the halo-induced quasinormal-mode frequency shift can be reproduced by a Kerr black hole with a larger inferred mass and a smaller dimensionless spin. Relative to a redshifted Kerr reference frequency constructed from the horizon properties, the residual fractional frequency shift scales approximately with a dimensionless measure of the halo density at the light ring. Independent electromagnetic measurements of the black-hole mass or spin could help break this degeneracy.
\end{abstract}

\maketitle

\sect{Introduction.}Astrophysical black holes (BHs) may be surrounded by gas, stars, and dark matter (DM)~\cite{Bertone:2016nfn}, which can form dense spikes near galactic nuclei~\cite{Gondolo_Silk_1999, Ullio:2001fb, Merritt:2002vj, Sadeghian_2013, Ferrer:2017xwm}. Such environments can introduce systematic uncertainties in gravitational-wave tests of gravity while providing a means of probing the surrounding matter~\cite{Barausse_2014, Cardoso_Maselli_2020, Bertone:2019irm, Cole_2023, Zwick_2025}. Extreme-mass-ratio inspirals (EMRIs) are particularly sensitive to environmental effects because they accumulate over many orbital cycles~\cite{Macedo:2013qea, Eda:2013gg, Kocsis_2011, Yunes_2011, Kavanagh:2020cfn, Speeney:2022ryg, Cardoso:2022whc, Destounis:2022obl, Duque_2024, Dyson_2025, Vicente_2025, Lui_2026b, Li_2026c}. For BH ringdowns~\cite{Dreyer:2003bv, Berti_2006}, matter away from the light ring (LR) changes the observable signal little~\cite{Barausse_2014, Spieksma_2025, Berti_2026}, while environmental perturbations can significantly affect the overtone spectrum and, in some cases, the fundamental mode~\cite{Jaramillo_2021, Jaramillo:2021tmt, Cheung_2022, Berti:2022xfj}. Previous studies of dark-matter effects on BH ringdowns have focused mainly on nonrotating spacetimes with different density profiles~\cite{Jusufi:2019ltj, Konoplya:2021ube, Konoplya_Zhidenko_2022, Daghigh:2022pcr, Daghigh:2023ixh, Figueiredo_2023, Liu:2024xcd, Liu:2025otw, Malik_2026, Yang_2026, Lutfuoglu_2026, Bhowmik:2026owi}, with rotating cases treated through approximate metrics~\cite{Liu:2022ygf}. Matter perturbations can also introduce additional late-time modes~\cite{Liang_2026}. For BHs embedded in Einstein-cluster halos~\cite{Einstein_1939, Cardoso_2022, Maeda:2024tsg, Fernandes:2025lon}, the dominant quasinormal-mode (QNM) frequency shift has been attributed to the halo's gravitational redshift~\cite{Cardoso_2022, Pezzella_2025}. This result has subsequently been extended to general anisotropic matter~\cite{Zhao_Pani_2026}, nonzero radial pressures~\cite{Chen_2026}, and matter extending to the horizon~\cite{Sadeghi_2026}.

We compute the axial-led and polar-led gravitational QNMs~\cite{Kokkotas:1999bd, Berti_2009, Konoplya:2011qq} of rotating BHs embedded in Einstein-cluster halos, using numerical background spacetimes that satisfy the full Einstein equations, for BH spins up to $\chi_{\rm BH}=0.9$.
The numerical background spacetimes and their light-ring properties were studied in Ref.~\cite{Fernandes_2025}, and scalar modes on them are reproduced by a redshifted Kerr spectrum at a renormalised spin~\cite{Destounis_2026}. We extend the METRICS framework~\cite{Chung_2023, Chung_2024, Chung_2024b} to these numerical backgrounds~\cite{Lui_Chung_2026}.
We include perturbations of both the metric and matter fields, and construct a Kerr reference frequency from horizon quantities to account for the dominant frequency shifts associated with changes in the effective Kerr mass and spin.
We find that the remaining fractional frequency shift is approximately proportional to the dimensionless halo density at the LR, $\delta_{\rm LR}$, with a coefficient depending on spin and parity (c.f. Figs.~\ref{fig:spin} and~\ref{fig:scaling}).

\sect{Conventions and mass definitions.}We set $G=c=1$ and express physical masses and lengths in units of the BH Smarr mass $\MBH$, defined as~\cite{Smarr_1973}
\begin{equation}
\MBH=\frac{\kappa A_H}{4\pi}+2\Omega_H J,
\end{equation}
where $\kappa$, $A_H$, $\Omega_H$, and $J$ denote the surface gravity, horizon area, angular velocity, and angular momentum of the BH, respectively.
In the presence of a halo, $\MBH$ generally differs from the total ADM mass $M$~\cite{ADM_1959}.
The halo carries no angular momentum, so $J$ denotes the angular momentum of the BH. Hence, the halo mass is denoted as $M_{\rm halo}=M-\MBH$ and the dimensionless BH spin is defined as $\chi_{\rm BH}\equiv J/\MBH^2$. Furthermore, We denote $M_h$ as the input mass parameter of the prescribed halo density profile, which is distinct from $M_{\rm halo}$.

\begin{figure*}[t]
\includegraphics[width=\textwidth]{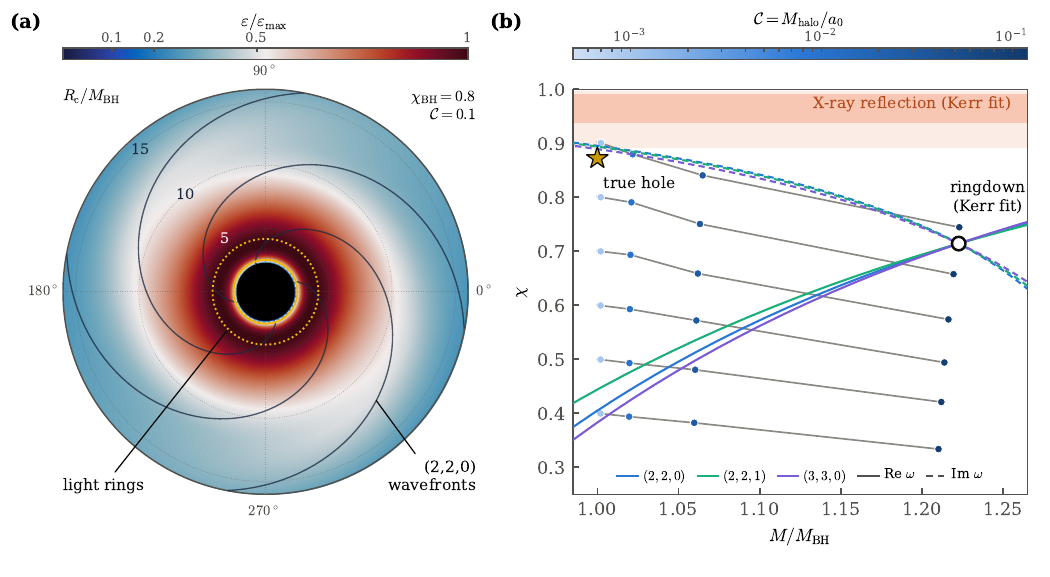}
\caption{(a) Equatorial plane of a black hole with $\chi_{\rm BH}=0.8$ embedded in a halo with $\mathcal{C}=\Mh/a_0=0.1$, shown in polar coordinates with circumferential radius $R_{\rm c}$ and azimuth $\phi$.
The colour represents the halo's energy density $\varepsilon$, normalised by its maximum, with the density distribution deformed by the fluid displacement associated with the polar-led $(2,2,0)$ mode (amplitude exaggerated).
The lines represent wavefronts of the metric perturbation, defined by $\mathrm{Re}\,[r\,h_{tt}e^{2i\phi}]=0$ at fixed time, which are gauge-dependent and shown for illustration.
The black disc marks the horizon, the dashed circle the ergosurface, and the gold circles the co-rotating (solid) and counter-rotating (dotted) light rings.
(b) For the halo with $\chi_{\rm BH}=0.872$ ($\Mh=10.3\,\MBH$, $a_0=101.5\,\MBH$), the Kerr mass and spin pairs that reproduce the real (solid) and imaginary (dashed) parts of the $(2,2,0)$, $(2,2,1)$, and $(3,3,0)$ frequencies intersect near a common point (circle), corresponding to a black hole with a larger mass and smaller spin than the true one (star).
An iron-line fit to the same black hole yields $\chi=0.97$, with the 68\% and 95\% intervals shaded~\cite{Lui_2026_Masquerade}.
The tracks show how the inferred Kerr mass and spin change as the halo grows at $a_0\approx100\,\MBH$, for black holes with fixed spins ranging from $\chi_{\rm BH}=0.4$ to $0.9$, coloured by the halo compactness $\mathcal{C}$.
}
\label{fig:portrait}
\end{figure*}

\sect{Black holes in Einstein-cluster halos.}We model the dark-matter halo as an Einstein cluster, an anisotropic fluid with vanishing radial pressure whose four-velocity coincides with that of zero-angular-momentum observers~\cite{Bardeen_1972, Fernandes_2025}.
Consequently, the halo carries no angular momentum.
We assume a Hernquist-type energy-density profile~\cite{Hernquist_1990}, characterized by the mass parameter $M_h$ and scale radius $a_0$, in the quasi-isotropic radial coordinate $\tilde r$.
The prescribed density vanishes at the horizon, while the tangential pressures are determined by the Einstein equations.
We express the stationary, axisymmetric background metric in quasi-isotropic coordinates as
\begin{equation}
\begin{split}
\dd s^2 ={}& -f\,\frac{N_-^2}{N_+^2}\,\dd t^2
+\frac{g}{f}\,N_+^4\Big[
h\left(\dd\tilde r^2+\tilde r^2\dd\theta^2\right)\\
&+\tilde r^2\sin^2\theta\,(\dd\phi-\varpi\,\dd t)^2
\Big],
\end{split}
\label{eq:metric}
\end{equation}
where $f$, $g$, $h$, and $\varpi$ are functions of $\tilde r$ and $\theta$, and $N_\pm=1\pm r_H/\tilde r$, with $r_H$ denoting the horizon radius in quasi-isotropic coordinates.
We construct the background solutions using the spectral solver of Refs.~\cite{Fernandes_2023, Fernandes_2025}, increasing $M_h$ from the Kerr limit while targeting fixed values of $\chi_{\rm BH}$. The numerical convergence tests are detailed in the Supplemental Material. 

For extended halos, the gravitational potential varies slowly near the horizon. This motivates an effective description in terms of a Kerr BH with mass $\mu$ and dimensionless spin $\chiloc$, subject to a uniform redshift $e^\Phi$. We construct this reference model from the numerical background metric in Eq.~\eqref{eq:metric}. The horizon angular velocity and surface gravity are given by
\begin{equation}
\Omega_H=\left.\varpi\right|_{\tilde r=r_H},
\qquad
\kappa=\left.\frac{f}{8r_H\sqrt{gh}}\right|_{\tilde r=r_H}.
\end{equation}
A uniform redshift multiplies $\Omega_H$ and $\kappa$ by the same factor, leaving their ratio unchanged. We therefore define $\chiloc$ through the Kerr relation
$\Omega_H/\kappa=\chiloc/\sqrt{1-\chiloc^2}$.
For rotating backgrounds, the local Kerr mass follows from $J=\mu^2\chiloc$, while the redshift factor is determined by
$e^\Phi=\kappa/\kappa_{\rm Kerr}(\mu,\chiloc)$.

For our numerical backgrounds, we find $\MBH\simeq e^\Phi\mu$ to better than $2\times10^{-3}$. It follows that
\begin{equation}
\chiloc\simeq e^{2\Phi}\chi_{\rm BH}.
\label{eq:chiloc}
\end{equation}
Since $e^\Phi<1$ for the backgrounds considered, $\chiloc<\chi_{\rm BH}$.
We then define the reference QNM frequency as that of the redshifted Kerr model,
\begin{equation}
\wref
=\frac{e^\Phi}{\mu}\,
\omega_{\rm Kerr}(\chiloc)
=\frac{\kappa}{\kappa_{\rm Kerr}(1,\chiloc)}\,
\omega_{\rm Kerr}(\chiloc),
\label{eq:wref}
\end{equation}
where $\omega_{\rm Kerr}(\chiloc)$ denotes the Kerr QNM frequency at unit mass~\cite{Teukolsky1973, Leaver_1986}.
Thus, $\wref$ is determined by the horizon quantities $\kappa$ and $\Omega_H$.
We quantify deviations from this reference model by the fractional difference $\omega/\wref-1$, which we call the remainder. Taking the local Kerr mass from the horizon area and $J$ instead, as in Ref.~\cite{Destounis_2026}, changes the reference at the order of the remainder (Supplemental Material).

\begin{figure}[!tbp]
\includegraphics[width=\columnwidth]{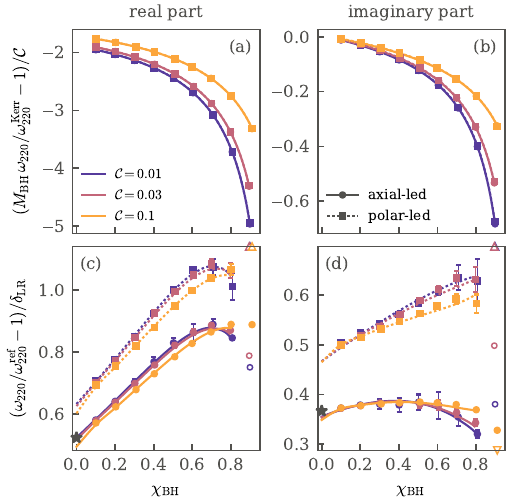}
\caption{The $(2,2,0)$ mode against the BH's spin at $a_0 \approx 100\,\MBH$, for $\mathcal{C} = 0.01$, $0.03$ and $0.1$. Panels (a) and (b) show the real and imaginary parts of the shift against a Kerr BH of the same $\MBH$ and $J$, per unit $\mathcal{C}$. Panels (c) and (d) show the remainder beyond the redshifted local Kerr mode, per unit $\dLR$. Circles are axial-led modes and squares are polar-led modes. The lines are the fit of Eq.~\eqref{eq:fit}, which in panels (c) and (d) stops at $\chi_{\rm BH} = 0.8$ and continues to a static BH. The stars are the exact static axial-led value, which the fit includes. The error bars are the changes with the weight of the conservation equations and with the radial resolution. Open symbols at $\chi_{\rm BH} = 0.9$ have numerical errors above $10\%$ of the remainder, and the triangles mark those outside the frame.}
\label{fig:spin}
\end{figure}

\sect{Metric and matter perturbations.}We enforce a Regge--Wheeler-type gauge~\cite{Regge:1957td}, in which the metric perturbations are described by six unknown scalar functions.
The halo perturbations are described by a Lagrangian fluid displacement $\xi^\mu$, introducing three additional unknown functions.
All nine functions can be expressed as a product of a function of $(r,\chi)$ and $e^{im\phi-i\omega t}$, where $\omega$ is the complex QNM frequency.
The perturbations are parametrized using prescribed tensorial templates and an asymptotic factor imposing ingoing and outgoing boundary conditions at the horizon and spatial infinity, respectively~\cite{Chung_2023, Chung:2024vaf, Chung:2025gyg, Lui_Chung_2026_PRL}.

The unknown functions are expanded in Chebyshev and associated Legendre polynomials, and the linearized Einstein--matter equations are collocated on a two-dimensional grid.
We construct the perturbation operator numerically at each collocation point using the background metric and its derivatives, without deriving the full coefficient functions symbolically.

For the matter perturbations, we impose $\Delta p_r=0$ and adopt the closure $\Delta p_i=c_i^2\Delta\varepsilon$, where $i=\theta,\phi$.
We take $c_i^2=p_i/\varepsilon$ as the baseline prescription, with an upper bound $c_i^2\leq1/3$, and assess the sensitivity to this choice in the Supplemental Material.
We supplement the linearized Einstein equations with the perturbed conservation equations $\delta(\nabla_\mu T^\mu{}_\nu)=0$.
These equations follow from the Einstein equations in the continuum, but are included to improve the numerical determination of the fluid displacement.
We assign the conservation equations a relative weight $w_E=0.01$ in the least-squares solve.
The numerical implementation and convergence tests are detailed in the Supplemental Material.

\sect{The leading-order frequency shift.}We quantify the halo-induced frequency shift relative to a vacuum Kerr BH with the same $\MBH$ and $J$ by $\Delta_{220}\equiv
\MBH\omega_{220}/\omega_{\rm Kerr}(\chi_{\rm BH})-1$. In the weak-halo regime, $\Delta_{220}$ scales linearly with the halo compactness $\mathcal C=M_{\rm halo}/a_0$ (c.f. Fig.~\ref{fig:scaling}a).
The leading contribution can be understood from the effective Kerr model introduced above.
Using $\MBH\simeq e^\Phi\mu$ and Eq.~\eqref{eq:chiloc}, the reference frequency satisfies
\begin{equation}
\frac{\MBH\wref}{\omega_{\rm Kerr}(\chi_{\rm BH})}
\simeq
e^{2\Phi}
\frac{\omega_{\rm Kerr}(\chiloc)}
{\omega_{\rm Kerr}(\chi_{\rm BH})}.
\end{equation}
For a nonrotating BH, the nearly uniform halo potential gives $\Phi\simeq-\mathcal C$, yielding a leading fractional shift of $-2\mathcal C$.
For rotating BHs, the change in $\chiloc$ introduces an additional spin-dependent contribution.

The reference frequency is equivalent to that of a vacuum Kerr BH with mass $M_{\rm fit}=\mu e^{-\Phi}$ and dimensionless spin $\chi_{\rm fit}=\chiloc$.
Hence, most of the halo-induced frequency shift can be absorbed into the inferred Kerr mass and spin.
As shown in Fig.~\ref{fig:portrait}b, the modes considered yield approximately consistent Kerr parameters. For the halo with $\mathcal C=0.1$, the inferred mass is $M_{\rm fit}\simeq1.22\MBH$, while the inferred spin is $\chi_{\rm fit}\simeq0.71$, compared with the true value $\chi_{\rm BH}\simeq0.87$. Thus, a ringdown-only analysis may not be sufficient to identify the halo.

\sect{Spin dependence and a fitting formula.}Figure~\ref{fig:spin} shows the spin dependence of the $(2,2,0)$ QNM frequency for $0.1\leq\chi_{\rm BH}\leq0.9$, with $a_0\approx100\,\MBH$.
The halo-induced frequency shift per unit compactness increases with spin.
In contrast, the residual frequency shift normalized by $\dLR$ depends weakly on the halo compactness, although it retains a dependence on the BH spin and perturbation sector.

We fit the computed $(2,2,0)$ QNM frequencies using
\begin{equation}
\MBH\,\omega_{220}
=
\Lambda_M\,\omega_{\rm Kerr}(\Lambda_\chi\chi_{\rm BH})
\left[1+\epsilon\,G\right],
\label{eq:fit}
\end{equation}
where $t=1-\sqrt{1-\chi_{\rm BH}}$, $\epsilon=\Mh\MBH/a_0^2$, and $\omega_{\rm Kerr}(\chi)$ denotes the Kerr QNM frequency at unit mass.
The factors $\Lambda_M=e^\Phi\MBH/\mu$ and $\Lambda_\chi=\chiloc/\chi_{\rm BH}$ account for the effective Kerr mass and spin, respectively.
The fitting expressions for $\Lambda_M$, $\Lambda_\chi$ and $G$ are
\begin{align}
\ln\Lambda_M ={}&
-2\mathcal{C}
+\mathcal{C}^2(0.2855+1.757t^2+1.834t^4)
\nonumber\\
&-15.07\,\mathcal{C}^3t^2
+\epsilon\bigl[
8.537-46.41t^2-7.19t^4
\nonumber\\
&+131\,\mathcal{C}t^2
+(2.164-19.35t^2)
\ln(a_0/100\,\MBH)
\bigr],
\label{eq:fitLM}\\
\ln\Lambda_\chi ={}&
\ln\Lambda_M
+\epsilon\bigl[
1.403-0.9385t^2
\nonumber\\
&+\mathcal{C}(-0.5067+4.891t^2)
\bigr], 
\label{eq:fitLc}
\end{align}
\begin{align}
G ={}&
g_0+g_1t+g_2t^2+g_3t^3
+\mathcal{C}(g_4+g_5t+g_6t^2)
\nonumber\\
&+g_7(100\,\MBH/a_0-1),
\label{eq:fitG}
\end{align}
where the coefficients $g_0,\ldots,g_7$ are listed in Table~\ref{tab:fit} for the axial-led and polar-led modes.
For $\mathcal{C}\geq0.005$, the fit reproduces the computed QNM frequencies to $5\times10^{-4}$ or better.
The root-mean-square relative errors of $G$ are $0.8\%$ for either parity. The residual contribution is numerically resolved
up to $\chi_{\rm BH}=0.8$ (c.f. Supplemental Material).

\begin{table}[!tbp]
\caption{Coefficients of the remainder in Eq.~\eqref{eq:fitG}, for the $(2,2,0)$ mode.}
\label{tab:fit}
\begin{ruledtabular}
\begin{tabular}{llll}
 & Term & Axial-led & Polar-led \\
\hline
$g_0$ & $1$ & $0.785 + 0.551i$ & $0.953 + 0.729i$ \\
$g_1$ & $t$ & $-0.297 - 1.212i$ & $-0.391 - 1.321i$ \\
$g_2$ & $t^2$ & $-0.043 + 1.628i$ & $0.172 + 2.123i$ \\
$g_3$ & $t^3$ & $-0.308 - 0.942i$ & $-0.623 - 1.316i$ \\
$g_4$ & $\mathcal{C}$ & $-0.319 - 0.203i$ & $-0.319 - 0.266i$ \\
$g_5$ & $\mathcal{C}\,t$ & $0.650 + 2.356i$ & $-0.036 + 2.084i$ \\
$g_6$ & $\mathcal{C}\,t^2$ & $1.636 - 2.515i$ & $2.621 - 3.493i$ \\
$g_7$ & $100\,\MBH/a_0 - 1$ & $-0.015 - 0.030i$ & $-0.036 - 0.005i$ \\
\end{tabular}
\end{ruledtabular}
\end{table}

\sect{The density at the light ring.}For a static Einstein cluster, the light-ring Lyapunov exponent is $\lambda=\Omega_{\rm LR}\sqrt{1-3m'_{\rm LR}}$
~\cite{Fonseca_2026}, where $m'=4\pi R_c^2\varepsilon$.
At the LR, $R_c=3m$, giving
\begin{equation}
m'_{\rm LR}=
\frac{\varepsilon(R_{\rm LR})}
{3m(R_{\rm LR})/(4\pi R_{\rm LR}^3)}
\equiv\dLR.
\end{equation}
The ratio $\lambda/\Omega_{\rm LR}$ is independent of the overall mass scale and is related to the ringdown
spectrum in the eikonal approximation, motivating $\dLR$ as a measure of the local halo effect.

We find that the residual difference between the $(2,2,0)$-mode frequency and the redshifted Kerr reference scales approximately linearly with the dimensionless halo density at the LR, $\omega_{220}/\wref-1\simeq k\,\dLR,$ where $k$ is a complex coefficient that depends on the BH spin and perturbation sector.
This scaling holds over four orders of magnitude in halo mass, with logarithmic slopes of $1.00$--$1.02$ (c.f. Fig.~\ref{fig:scaling}b).
The coefficient $k$ is of order unity, and its spin dependence is shown in Fig.~\ref{fig:spin}.
The fitted coefficients, numerical uncertainties, and dependence on the fluid closure are detailed in the Supplemental Material.
\begin{figure}[!tbp]
\includegraphics[width=\columnwidth]{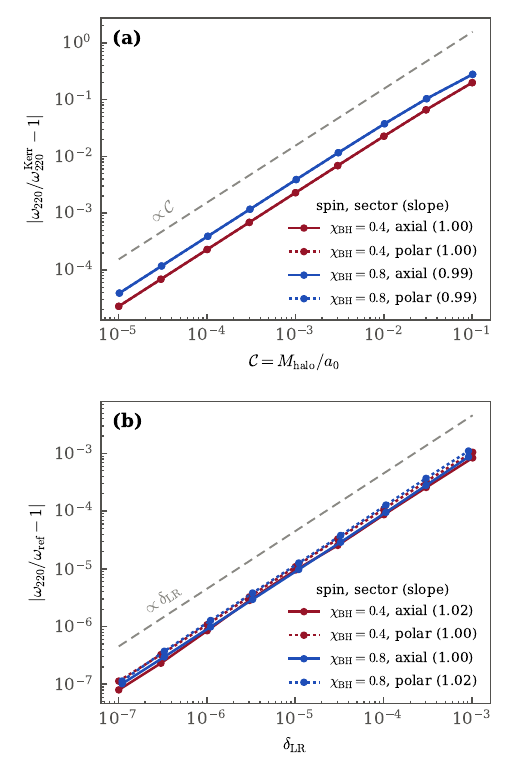}
\caption{The light-halo limit for $\chi_{\rm BH} = 0.4$ (red) and $0.8$ (blue), axial-led (solid) and polar-led (dotted) $(2,2,0)$ modes. (a) The shift against the mode $\omega^{\rm Kerr}_{220}$ of a Kerr black hole of the same mass and spin, against the compactness $\mathcal{C} = \Mh/a_0$. (b) The remainder beyond the redshifted local Kerr mode, against the halo's density at the LR relative to the BH's, $\dLR$. The grey dashed lines are linear guides, and the legends give each curve's fitted slope.}
\label{fig:scaling}
\end{figure}

\begin{figure*}[t]
\includegraphics[width=\textwidth]{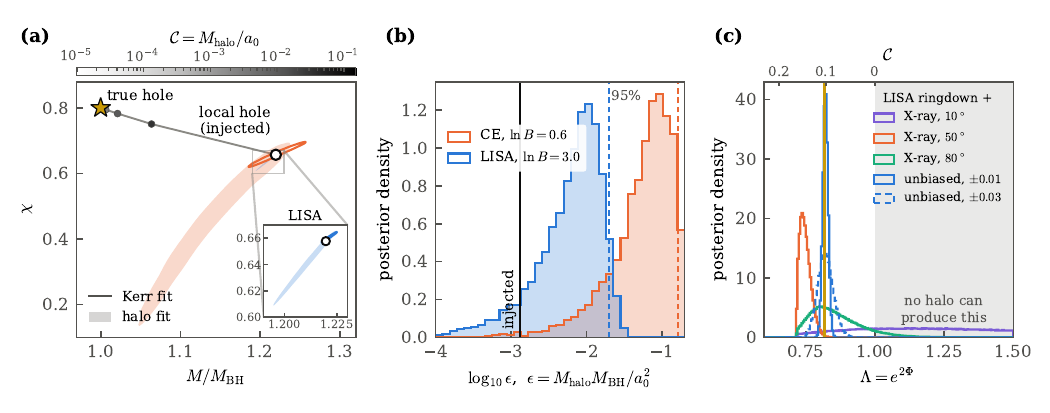}
\caption{The halo of Fig.~\ref{fig:portrait}(a) observed with the $(2,2,0)$ and $(3,3,0)$ modes by Cosmic Explorer (CE) at a signal-to-noise ratio (SNR) of 100 (orange) and by LISA at SNR of 1000 (blue).  (a) The $90\%$ credible regions for the mass and spin of a Kerr fit (lines) and of a fit that adds the halo (shaded), with the LISA regions enlarged in the inset. The star is the true BH and the circle is the local, redshifted BH that the ringdown sees. The grey track follows the local BH along the $\chi_{\rm BH} = 0.8$ halo sequence as the halo grows, and its shading gives the compactness $\mathcal{C}$. (b) The posterior of $\epsilon = \Mh\MBH/a_0^2$ in the fits with the halo, with the injected value (solid) and the $95\%$ upper limits (dashed). The prior is flat in $\epsilon$ up to $0.2$, which on this logarithmic axis rises toward large $\epsilon$, so the peaks reflect the prior and not a measurement. $\ln B$ is the Bayes factor of Kerr over the halo model. (c) $\Lambda = e^{2\Phi}$ from the LISA ringdown of the halo of Fig.~\ref{fig:portrait}(b), combined with its X-ray reflection spin at three inclinations, taken as the true spin, and with a spin measured without bias to $\pm0.01$ and $\pm0.03$. The gold line is the true value, and the top axis gives $\mathcal{C}$.}
\label{fig:reach}
\end{figure*}

\sect{Constraints from the ringdown.} We consider ringdown signals consisting of the
$(2,2,0)$ and $(3,3,0)$ modes for the halo configuration shown in Fig.~\ref{fig:portrait}(a).
For Cosmic Explorer (CE)~\cite{Reitze_2019, Evans_2021}, we consider a GW250114-like remnant with $M_{\mathrm{BH}}=63M_{\odot}$ and $\chi_{\mathrm{BH}}=0.8$, at a signal-to-noise ratio (SNR) of $\rho=100$.
For LISA~\cite{Amaro_Seoane_2017, LISA_2024}, we consider a $10^6\,M_\odot$ merger with $\chi_{\mathrm{BH}}=0.8$ at $z=1$, with $\rho=1000$~\cite{Berti_2006}.
We analyse the injected signals using both the vacuum Kerr model and a model including
the additional halo parameter $\epsilon$ (Fig.~\ref{fig:reach} and Supplemental Material).

The Kerr model yields effective mass and spin parameters that differ significantly from the injected black-hole parameters.
Allowing for the halo parameter broadens the posterior distributions without recovering the injected mass and spin.

We define the Bayes factor as $\mathcal{B}^{\mathrm{Kerr}}_{\mathrm{halo}} =\mathcal{Z}_{\mathrm{Kerr}}/ \mathcal{Z}_{\mathrm{halo}}$, where $\mathcal{Z}_{\mathrm{Kerr}}$ and $\mathcal{Z}_{\mathrm{halo}}$ are the Bayesian evidences for the vacuum Kerr and halo models, respectively.
The analyses favour Kerr, with $\ln\mathcal{B}^{\mathrm{Kerr}}_{\mathrm{halo}} =0.6$ and $3.0$ for CE and LISA, respectively.
The corresponding $95\%$ upper limits on $\epsilon$ are $0.16$ and $0.020$. These results indicate that the halo cannot be identified from the ringdown alone in the scenarios considered.

An independent measurement of the black-hole spin can help break the degeneracy between the halo-induced frequency shift and the Kerr parameters.
In the weak-halo regime, the redshifted Kerr reference corresponds to an effective spin $\chiloc\simeq\Lambda\chi_{\rm BH}$ and mass $\MBH/\Lambda$, where $\Lambda=e^{2\Phi}\simeq1-2\mathcal{C}$.
For the halo shown in Fig.~\ref{fig:portrait}(b), a simulated LISA ringdown combined with an independent, unbiased spin measurement with uncertainty $\pm0.03$ yields $\mathcal{C}=0.101$, with a $90\%$ credible interval of $0.072$--$0.127$, excluding the vacuum Kerr hypothesis at more than $4.6\sigma$.
A ringdown with signal-to-noise ratio $\rho=100$ provides comparable constraints (Fig.~\ref{fig:reach}c).
However, electromagnetic spin measurements may also be affected by the halo.
In particular, X-ray reflection spectroscopy infers the spin from the iron-line profile
~\cite{Reynolds:2020jwt, Bambi:2020jpe}, which can be modified by the surrounding matter ~\cite{Lui_2026_Masquerade}.
Consequently, combining gravitational-wave and electromagnetic measurements requires accounting for their different responses to the halo. 
An inspiral, which probes the gravitational potential over a range of orbital radii, offers another possibility~\cite{Lui_2026b}.

\sect{Concluding remarks.}We have computed the gravitational QNMs of rapidly rotating BHs embedded in DM halos, including perturbations of both the metric and halo matter.
We find that most of the effects on QNMFs due to DM halos are degenerate with changes in the mass and dimensionless spin of a vacuum Kerr BH.
Relative to the redshifted Kerr reference frequency, the remaining fractional frequency shift scales approximately as $k\,\dLR$, where $k$ is a complex coefficient of order unity that depends on spin and perturbation sector.
For the depleted Einstein-cluster halos considered here, the matter density vanishes at the light ring, and the
remaining frequency shift is strongly suppressed.
Consequently, identifying the presence of a halo from ringdown measurements alone may be difficult, while independent measurements of the BH mass or spin could help break this degeneracy.

Our results open up several lines of research. 
Natural next steps include developing a kinetic (Vlasov) description of the halo~\cite{Mach_2026}, examining other halo density profiles, and computing higher overtones and excitation factors~\cite{Leaver_1986, Berti_Cardoso_2006}.
The numerical backgrounds may also be used to investigate extreme-mass-ratio inspirals in black-hole environments~\cite{Maselli_2021, Barsanti_2022}.

\sect{Acknowledgement.}This work employs large language models (LLMs), specifically Claude Opus 5.5 for coding, optimization, and documentation, and ChatGPT 5.6 Sol High for manuscript structuring and drafting. The authors maintained strict oversight over all LLM applications and rigorously reviewed all generated content. L.L. was supported by the Beijing Natural Science Foundation (No.~IS25014). A.K.W.C. acknowledges full support from the Title-E Fellowship at St John's College, University of Cambridge.

\sect{Data availability.}The code which produced the results reported in this work is available at \url{https://github.com/leiflui/QNMF_in_DM_Halo}. 

\sect{End Matter.}
While finalizing this manuscript, we became aware of Ref.~\cite{Destounis_2026, Destounis:2026bkj}, which addresses related questions.  The present work was carried out independently of that study.
\bibliographystyle{apsrev4-2}
\bibliography{main}

@PREAMBLE{
 "\providecommand{\noopsort}[1]{}" 
 # "\providecommand{\singleletter}[1]{#1}%" 
}

@article{Teukolsky1973,
    author = "Teukolsky, Saul A.",
    title = "{Perturbations of a rotating black hole. 1. Fundamental equations for gravitational electromagnetic and neutrino field perturbations}",
    doi = "10.1086/152444",
    journal = "Astrophys. J.",
    volume = "185",
    pages = "635--647",
    year = "1973"
}

@article{Bardeen_1972,
       author = {{Bardeen}, James M. and {Press}, William H. and {Teukolsky}, Saul A.},
        title = "{Rotating Black Holes: Locally Nonrotating Frames, Energy Extraction, and Scalar Synchrotron Radiation}",
      journal = {\apj},
         year = 1972,
        month = dec,
       volume = {178},
        pages = {347-370},
          doi = {10.1086/151796},
       adsurl = {https://ui.adsabs.harvard.edu/abs/1972ApJ...178..347B}
}

@article{Dyson_2025,
  title = {Environmental Effects in Extreme-Mass-Ratio Inspirals: Perturbations to the Environment in Kerr Spacetimes},
  author = {Dyson, Conor and Spieksma, Thomas F. M. and Brito, Richard and van de Meent, Maarten and Dolan, Sam},
  journal = {Phys. Rev. Lett.},
  volume = {134},
  issue = {21},
  pages = {211403},
  numpages = {8},
  year = {2025},
  month = {May},
  publisher = {American Physical Society},
  doi = {10.1103/PhysRevLett.134.211403},
  url = {https://link.aps.org/doi/10.1103/PhysRevLett.134.211403}
}

@misc{Amaro_Seoane_2017,
      title={Laser Interferometer Space Antenna}, 
      author={Pau Amaro-Seoane and Heather Audley and Stanislav Babak and John Baker and Enrico Barausse and Peter Bender and Emanuele Berti and Pierre Binetruy and Michael Born and Daniele Bortoluzzi and others},
      year={2017},
      eprint={1702.00786},
      archivePrefix={arXiv},
      primaryClass={astro-ph.IM},
      url={https://arxiv.org/abs/1702.00786}, 
}

@misc{LISA_2024,
      title="{{LISA} Definition Study Report}", 
      author={Monica Colpi and Karsten Danzmann and Martin Hewitson and Kelly Holley-Bockelmann and Philippe Jetzer and Gijs Nelemans and Antoine Petiteau and David Shoemaker and Carlos Sopuerta and Robin Stebbins and others},
      year={2024},
      eprint={2402.07571},
      archivePrefix={arXiv},
      primaryClass={astro-ph.CO},
      url={https://arxiv.org/abs/2402.07571}, 
}

@article{Vicente_2025,
  title = {Fully Relativistic Treatment of Extreme Mass-Ratio Inspirals in Collisionless Environments},
  author = {Vicente, Rodrigo and Karydas, Theophanes K. and Bertone, Gianfranco},
  journal = {Phys. Rev. Lett.},
  volume = {135},
  issue = {21},
  pages = {211401},
  numpages = {9},
  year = {2025},
  month = {Nov},
  publisher = {American Physical Society},
  doi = {10.1103/s4wh-x6c4},
  url = {https://link.aps.org/doi/10.1103/s4wh-x6c4}
}

@article{Kocsis_2011,
  title = {Observable signatures of extreme mass-ratio inspiral black hole binaries embedded in thin accretion disks},
  author = {Kocsis, Bence and Yunes, Nicol\'as and Loeb, Abraham},
  journal = {Phys. Rev. D},
  volume = {84},
  issue = {2},
  pages = {024032},
  numpages = {41},
  year = {2011},
  month = {Jul},
  publisher = {American Physical Society},
  doi = {10.1103/PhysRevD.84.024032},
  url = {https://link.aps.org/doi/10.1103/PhysRevD.84.024032}
}

@article{Yunes_2011,
  title = {Imprint of Accretion Disk-Induced Migration on Gravitational Waves from Extreme Mass Ratio Inspirals},
  author = {Yunes, Nicol\'as and Kocsis, Bence and Loeb, Abraham and Haiman, Zolt\'an},
  journal = {Phys. Rev. Lett.},
  volume = {107},
  issue = {17},
  pages = {171103},
  numpages = {5},
  year = {2011},
  month = {Oct},
  publisher = {American Physical Society},
  doi = {10.1103/PhysRevLett.107.171103},
  url = {https://link.aps.org/doi/10.1103/PhysRevLett.107.171103}
}

@article{Zwick_2025,
  title = {Dissecting environmental effects with eccentric gravitational wave sources},
  author = {Zwick, Lorenz and Hendriks, Kai and O'Neill, David and Tak\'atsy, J\'anos and Kirkeberg, Philip and Tiede, Christopher and Stegmann, Jakob and Samsing, Johan and D'Orazio, Daniel J.},
  journal = {Phys. Rev. D},
  volume = {112},
  issue = {6},
  pages = {063005},
  numpages = {21},
  year = {2025},
  month = {Sep},
  publisher = {American Physical Society},
  doi = {10.1103/lz7k-bvjf},
  url = {https://link.aps.org/doi/10.1103/lz7k-bvjf}
}

@article{Mach_2026,
  title = {Accretion of a Vlasov gas by a Kerr black hole},
  author = {Mach, Patryk and Momennia, Mehrab and Sarbach, Olivier},
  journal = {Phys. Rev. D},
  volume = {113},
  issue = {4},
  pages = {044068},
  numpages = {34},
  year = {2026},
  month = {Feb},
  publisher = {American Physical Society},
  doi = {10.1103/n9pn-2nx2},
  url = {https://link.aps.org/doi/10.1103/n9pn-2nx2}
}

@article{Lui_2026b,
  title = {Pitching Cosmic Curveballs: Environmental Effects on Extreme-Mass-Ratio Inspirals with Spinning Secondaries},
  author = {Lui, Leif and Drummond, Lisa V. and Torres-Orjuela, Alejandro},
  journal = {Phys. Rev. Lett.},
  volume = {137},
  issue = {12},
  pages = {121403},
  numpages = {10},
  year = {2026},
  month = {Sep},
  publisher = {American Physical Society},
  doi = {10.1103/dy3h-65ty},
  url = {https://link.aps.org/doi/10.1103/dy3h-65ty}
}

@article{Fernandes_2023,
   title={A new approach and code for spinning black holes in modified gravity},
   volume={40},
   ISSN={1361-6382},
   url={http://dx.doi.org/10.1088/1361-6382/ace232},
   DOI={10.1088/1361-6382/ace232},
   number={16},
   journal={Classical and Quantum Gravity},
   publisher={IOP Publishing},
   author={Fernandes, Pedro G S and Mulryne, David J},
   year={2023},
   month=July, pages={165001}}

@article{Fernandes_2025,
  title = {Spinning Black Holes in Astrophysical Environments},
  author = {Fernandes, Pedro G. S. and Cardoso, Vitor},
  journal = {Phys. Rev. Lett.},
  volume = {135},
  issue = {21},
  pages = {211403},
  numpages = {7},
  year = {2025},
  month = {Nov},
  publisher = {American Physical Society},
  doi = {10.1103/9shv-5d21},
  url = {https://link.aps.org/doi/10.1103/9shv-5d21}
}

@article{Chung_2023,
  title = {Spectral method for the gravitational perturbations of black holes: Schwarzschild background case},
  author = {Chung, Adrian Ka-Wai and Wagle, Pratik and Yunes, Nicol\'as},
  journal = {Phys. Rev. D},
  volume = {107},
  issue = {12},
  pages = {124032},
  numpages = {38},
  year = {2023},
  month = {Jun},
  publisher = {American Physical Society},
  doi = {10.1103/PhysRevD.107.124032},
  url = {https://link.aps.org/doi/10.1103/PhysRevD.107.124032}
}

@article{Chung_2024,
  title = {Spectral method for metric perturbations of black holes: Kerr background case in general relativity},
  author = {Chung, Adrian Ka-Wai and Wagle, Pratik and Yunes, Nicol\'as},
  journal = {Phys. Rev. D},
  volume = {109},
  issue = {4},
  pages = {044072},
  numpages = {29},
  year = {2024},
  month = {Feb},
  publisher = {American Physical Society},
  doi = {10.1103/PhysRevD.109.044072},
  url = {https://link.aps.org/doi/10.1103/PhysRevD.109.044072}
}

@article{Chung_2024b,
  title = {Ringing Out General Relativity: Quasinormal Mode Frequencies for Black Holes of Any Spin in Modified Gravity},
  author = {Chung, Adrian Ka-Wai and Yunes, Nicol\'as},
  journal = {Phys. Rev. Lett.},
  volume = {133},
  issue = {18},
  pages = {181401},
  numpages = {6},
  year = {2024},
  month = {Oct},
  publisher = {American Physical Society},
  doi = {10.1103/PhysRevLett.133.181401},
  url = {https://link.aps.org/doi/10.1103/PhysRevLett.133.181401}
}

@article{Chung:2024vaf,
    author = "Chung, Adrian Ka-Wai and Yunes, Nicolas",
    title = "{Quasinormal mode frequencies and gravitational perturbations of black holes with any subextremal spin in modified gravity through METRICS: The scalar-Gauss-Bonnet gravity case}",
    eprint = "2406.11986",
    archivePrefix = "arXiv",
    primaryClass = "gr-qc",
    doi = "10.1103/PhysRevD.110.064019",
    journal = "Phys. Rev. D",
    volume = "110",
    number = "6",
    pages = "064019",
    year = "2024"
}

@article{Chung:2025gyg,
    author = "Chung, Adrian Ka-Wai and Lam, Kelvin Ka-Ho and Yunes, Nicolas",
    title = "{Quasinormal mode frequencies and gravitational perturbations of spinning black holes in modified gravity through METRICS: The dynamical Chern-Simons gravity case}",
    eprint = "2503.11759",
    archivePrefix = "arXiv",
    primaryClass = "gr-qc",
    doi = "10.1103/g83n-rrlj",
    journal = "Phys. Rev. D",
    volume = "111",
    number = "12",
    pages = "124052",
    year = "2025"
}

@article{Pezzella_2025,
  title = {Quasinormal modes of black holes embedded in halos of matter},
  author = {Pezzella, Laura and Destounis, Kyriakos and Maselli, Andrea and Cardoso, Vitor},
  journal = {Phys. Rev. D},
  volume = {111},
  issue = {6},
  pages = {064026},
  numpages = {13},
  year = {2025},
  month = {Mar},
  publisher = {American Physical Society},
  doi = {10.1103/PhysRevD.111.064026},
  url = {https://link.aps.org/doi/10.1103/PhysRevD.111.064026}
}

@article{Hartle_1967,
       author = {{Hartle}, James B.},
        title = "{Slowly Rotating Relativistic Stars. I. Equations of Structure}",
      journal = {\apj},
         year = 1967,
        month = dec,
       volume = {150},
        pages = {1005},
          doi = {10.1086/149400},
       adsurl = {https://ui.adsabs.harvard.edu/abs/1967ApJ...150.1005H}
}

@article{Stein_2019,
  author  = {Stein, Leo C.},
  title   = {qnm: A {Python} package for calculating {Kerr} quasinormal modes, separation constants, and spherical-spheroidal mixing coefficients},
  journal = {J. Open Source Softw.},
  volume  = {4},
  number  = {42},
  pages   = {1683},
  year    = {2019}
}

@article{Barsanti_2022,
    author = "Barsanti, Susanna and Maselli, Andrea and Sotiriou, Thomas P. and Gualtieri, Leonardo",
    title = "{Detecting Massive Scalar Fields with Extreme Mass-Ratio Inspirals}",
    eprint = "2212.03888",
    archivePrefix = "arXiv",
    primaryClass = "gr-qc",
    doi = "10.1103/PhysRevLett.131.051401",
    journal = "Phys. Rev. Lett.",
    volume = "131",
    number = "5",
    pages = "051401",
    year = "2023"
}

@article{Maselli_2021,
    author = "Maselli, Andrea and Franchini, Nicola and Gualtieri, Leonardo and Sotiriou, Thomas P. and Barsanti, Susanna and Pani, Paolo",
    title = "{Detecting fundamental fields with LISA observations of gravitational waves from extreme mass-ratio inspirals}",
    eprint = "2106.11325",
    archivePrefix = "arXiv",
    primaryClass = "gr-qc",
    doi = "10.1038/s41550-021-01589-5",
    journal = "Nature Astron.",
    volume = "6",
    number = "4",
    pages = "464--470",
    year = "2022"
}

@article{Cole_2023,
   title={Distinguishing environmental effects on binary black hole gravitational waveforms},
   volume={7},
   ISSN={2397-3366},
   url={http://dx.doi.org/10.1038/s41550-023-01990-2},
   DOI={10.1038/s41550-023-01990-2},
   number={8},
   journal={Nature Astronomy},
   publisher={Springer Science and Business Media LLC},
   author={Cole, Philippa S. and Bertone, Gianfranco and Coogan, Adam and Gaggero, Daniele and Karydas, Theophanes and Kavanagh, Bradley J. and Spieksma, Thomas F. M. and Tomaselli, Giovanni Maria},
   year={2023},
   pages={943–950} }

@article{Fonseca_2026,
   title={Matter environments around black holes: Geodesics, light rings, and ultracompact configurations},
   volume={113},
   ISSN={2470-0029},
   url={http://dx.doi.org/10.1103/x95d-ry14},
   DOI={10.1103/x95d-ry14},
   number={12},
   journal={Physical Review D},
   publisher={American Physical Society (APS)},
   author={Fonseca, Dylan S. and Macedo, Caio F. B. and Corrêa, Mateus Malato and Rubiera-Garcia, Diego},
   year={2026},
   month=June }

@article{Spieksma_2025,
  title = {Black Hole Spectroscopy in Environments: Detectability Prospects},
  author = {Spieksma, Thomas F. M. and Cardoso, Vitor and Carullo, Gregorio and Della Rocca, Matteo and Duque, Francisco},
  journal = {Phys. Rev. Lett.},
  volume = {134},
  issue = {8},
  pages = {081402},
  numpages = {8},
  year = {2025},
  month = {Feb},
  publisher = {American Physical Society},
  doi = {10.1103/PhysRevLett.134.081402},
  url = {https://link.aps.org/doi/10.1103/PhysRevLett.134.081402}
}

@article{Duque_2024,
   title={Extreme-Mass-Ratio Inspirals in Ultralight Dark Matter},
   volume={133},
   pages={121404},
   ISSN={1079-7114},
   url={http://dx.doi.org/10.1103/PhysRevLett.133.121404},
   DOI={10.1103/physrevlett.133.121404},
   number={12},
   journal={Phys. Rev. Lett.},
   publisher={American Physical Society (APS)},
   author={Duque, Francisco and Macedo, Caio F. B. and Vicente, Rodrigo and Cardoso, Vitor},
   year={2024},
   month=Sept }

@misc{Lui_Chung_2026,
  author       = {Leif Lui and Adrian Ka-Wai Chung},
  title        = {Supplementary Material for Quasinormal modes of rotating black holes with ultralight scalar fields},
  year         = {2026},
  howpublished = {To be Published}
}

@article{Bertone:2016nfn,
    author = "Bertone, Gianfranco and Hooper, Dan",
    title = "{History of dark matter}",
    eprint = "1605.04909",
    archivePrefix = "arXiv",
    primaryClass = "astro-ph.CO",
    reportNumber = "FERMILAB-PUB-16-157-A",
    doi = "10.1103/RevModPhys.90.045002",
    journal = "Rev. Mod. Phys.",
    volume = "90",
    number = "4",
    pages = "045002",
    year = "2018"
}

@article{Berti_2009,
   title={Quasinormal modes of black holes and black branes},
   volume={26},
   ISSN={1361-6382},
   url={http://dx.doi.org/10.1088/0264-9381/26/16/163001},
   DOI={10.1088/0264-9381/26/16/163001},
   number={16},
   journal={Classical and Quantum Gravity},
   publisher={IOP Publishing},
   author={Berti, Emanuele and Cardoso, Vitor and Starinets, Andrei O},
   year={2009},
   month=July, pages={163001} }

@article{Berti_2026,
   title={Black hole spectroscopy: from theory to experiment},
   volume={43},
   ISSN={1361-6382},
   url={http://dx.doi.org/10.1088/1361-6382/ae59e2},
   DOI={10.1088/1361-6382/ae59e2},
   number={12},
   journal={Classical and Quantum Gravity},
   publisher={IOP Publishing},
   author={Berti, Emanuele and Cardoso, Vitor and Carullo, Gregorio and Abedi, Jahed and Afshordi, Niayesh and Albanesi, Simone and Baibhav, Vishal and Bhagwat, Swetha and Luis Blázquez-Salcedo, José and Bonga, Béatrice and others},
   year={2026},
   month=June, pages={123001} }

@article{Leaver_1986,
    author = "Leaver, Edward W.",
    title = "{Spectral decomposition of the perturbation response of the Schwarzschild geometry}",
    doi = "10.1103/PhysRevD.34.384",
    journal = "Phys. Rev. D",
    volume = "34",
    pages = "384--408",
    year = "1986"
}

@article{Cardoso_2022,
    author = "Cardoso, Vitor and Destounis, Kyriakos and Duque, Francisco and Panosso Macedo, Rodrigo and Maselli, Andrea",
    title = "{Black holes in galaxies: Environmental impact on gravitational-wave generation and propagation}",
    eprint = "2109.00005",
    archivePrefix = "arXiv",
    primaryClass = "gr-qc",
    doi = "10.1103/PhysRevD.105.L061501",
    journal = "Phys. Rev. D",
    volume = "105",
    pages = "L061501",
    year = "2022"
}

@misc{Zhao_Pani_2026,
    author = "Zhao, Yu-Qian and Pani, Paolo",
    title = "{Quasinormal modes and tidal responses of black holes in generic anisotropic matter environments}",
    eprint = "2606.11380",
    archivePrefix = "arXiv",
    primaryClass = "gr-qc",
    year = "2026"
}

@misc{Chen_2026,
    author = "Chen, Che-Yu and Hassanabadi, Hassan and Zare, Soroush",
    title = "{Quasinormal-mode redshifts of black holes in galactic halos with radial pressures}",
    eprint = "2609.27379",
    archivePrefix = "arXiv",
    primaryClass = "gr-qc",
    year = "2026"
}

@misc{Sadeghi_2026,
    author = "Sadeghi, Armin and Firouzjaee, Javad T. and Fakhry, Saeed",
    title = "{Black Hole Shadows and Quasinormal Modes with Dark Matter at the Horizon}",
    eprint = "2610.30312",
    archivePrefix = "arXiv",
    primaryClass = "gr-qc",
    year = "2026"
}

@misc{Lui_Chung_2026_PRL,
    author = "Lui, Leif and Chung, Adrian Ka-Wai",
    title = "{Quasinormal modes of rotating black holes with ultralight scalar fields}",
    eprint = "2610.16054",
    archivePrefix = "arXiv",
    primaryClass = "gr-qc",
    year = "2026"
}

@misc{Lui_2026_Masquerade,
    author = "Lui, Leif and Zhang, Zijian and Torres-Orjuela, Alejandro",
    title = "{A Dark Matter Masquerade: Degeneracies in Black Hole and Accretion Inference from X-ray Reflection Measurements and Prospects for Compact Dark Matter Halo Constraints}",
    eprint = "2608.20752",
    archivePrefix = "arXiv",
    primaryClass = "astro-ph.HE",
    year = "2026"
}

@article{Pani_2013,
    author = "Pani, Paolo and Berti, Emanuele and Gualtieri, Leonardo",
    title = "{Scalar, Electromagnetic and Gravitational Perturbations of Kerr-Newman Black Holes in the Slow-Rotation Limit}",
    eprint = "1307.7315",
    archivePrefix = "arXiv",
    primaryClass = "gr-qc",
    doi = "10.1103/PhysRevD.88.064048",
    journal = "Phys. Rev. D",
    volume = "88",
    pages = "064048",
    year = "2013"
}

@article{Einstein_1939,
    author = "Einstein, Albert",
    title = "{On a Stationary System With Spherical Symmetry Consisting of Many Gravitating Masses}",
    journal = "Ann. Math.",
    volume = "40",
    pages = "922--936",
    year = "1939"
}

@article{Hartle_Thorne_1968,
    author = "Hartle, James B. and Thorne, Kip S.",
    title = "{Slowly Rotating Relativistic Stars. II. Models for Neutron Stars and Supermassive Stars}",
    journal = "Astrophys. J.",
    volume = "153",
    pages = "807",
    year = "1968"
}

@article{Jaramillo_2021,
    author = "Jaramillo, Jos{\'e} Luis and Panosso Macedo, Rodrigo and Al Sheikh, Lamis",
    title = "{Pseudospectrum and Black Hole Quasinormal Mode Instability}",
    eprint = "2004.06434",
    archivePrefix = "arXiv",
    primaryClass = "gr-qc",
    doi = "10.1103/PhysRevX.11.031003",
    journal = "Phys. Rev. X",
    volume = "11",
    pages = "031003",
    year = "2021"
}

@article{Flanagan_Hughes_1998,
  author = {Flanagan, \'Eanna \'E. and Hughes, Scott A.},
  title = {Measuring gravitational waves from binary black hole coalescences. {I}. {S}ignal to noise for inspiral, merger, and ringdown},
  journal = {Phys. Rev. D},
  volume = {57},
  pages = {4535},
  year = {1998},
  doi = {10.1103/PhysRevD.57.4535},
  eprint = {gr-qc/9701039},
  archivePrefix = {arXiv}
}

@article{Berti_2006,
  author = {Berti, Emanuele and Cardoso, Vitor and Will, Clifford M.},
  title = {On gravitational-wave spectroscopy of massive black holes with the space interferometer {LISA}},
  journal = {Phys. Rev. D},
  volume = {73},
  pages = {064030},
  year = {2006},
  doi = {10.1103/PhysRevD.73.064030},
  eprint = {gr-qc/0512160},
  archivePrefix = {arXiv}
}

@article{Robson_2019,
  author = {Robson, Travis and Cornish, Neil J. and Liu, Chang},
  title = {The construction and use of {LISA} sensitivity curves},
  journal = {Class. Quantum Grav.},
  volume = {36},
  pages = {105011},
  year = {2019},
  doi = {10.1088/1361-6382/ab1101},
  eprint = {1803.01944},
  archivePrefix = {arXiv}
}

@article{Ashton_2019,
  author = {Ashton, Gregory and others},
  title = {{BILBY}: A user-friendly {B}ayesian inference library for gravitational-wave astronomy},
  journal = {Astrophys. J. Suppl.},
  volume = {241},
  pages = {27},
  year = {2019},
  doi = {10.3847/1538-4365/ab06fc},
  eprint = {1811.02042},
  archivePrefix = {arXiv}
}

@article{Speagle_2020,
  author = {Speagle, Joshua S.},
  title = {{dynesty}: a dynamic nested sampling package for estimating {B}ayesian posteriors and evidences},
  journal = {Mon. Not. R. Astron. Soc.},
  volume = {493},
  pages = {3132},
  year = {2020},
  doi = {10.1093/mnras/staa278},
  eprint = {1904.02180},
  archivePrefix = {arXiv}
}

@article{GRAVITY_2020,
  author = {{GRAVITY Collaboration} and Abuter, R. and others},
  title = {Detection of the {S}chwarzschild precession in the orbit of the star {S2} near the {G}alactic centre massive black hole},
  journal = {Astron. Astrophys.},
  volume = {636},
  pages = {L5},
  year = {2020},
  eprint = {2004.07187},
  archivePrefix = {arXiv}
}

@article{GRAVITY_2022,
  author = {{GRAVITY Collaboration} and Abuter, R. and others},
  title = {Mass distribution in the {G}alactic {C}enter based on interferometric astrometry of multiple stellar orbits},
  journal = {Astron. Astrophys.},
  volume = {657},
  pages = {L12},
  year = {2022},
  eprint = {2112.07478},
  archivePrefix = {arXiv}
}

@article{Barausse_2014,
  title = {Can environmental effects spoil precision gravitational-wave astrophysics?},
  author = {Barausse, Enrico and Cardoso, Vitor and Pani, Paolo},
  journal = {Phys. Rev. D},
  volume = {89},
  pages = {104059},
  year = {2014},
  doi = {10.1103/PhysRevD.89.104059},
  eprint = {1404.7149},
  archivePrefix = {arXiv}
}

@article{Cardoso_Maselli_2020,
  title = {Constraints on the astrophysical environment of binaries with gravitational-wave observations},
  author = {Cardoso, Vitor and Maselli, Andrea},
  journal = {Astron. Astrophys.},
  volume = {644},
  pages = {A147},
  year = {2020},
  doi = {10.1051/0004-6361/202037654}
}

@article{Cheung_2022,
  title = {Destabilizing the Fundamental Mode of Black Holes: The Elephant and the Flea},
  author = {Cheung, Mark Ho-Yeuk and Destounis, Kyriakos and Macedo, Rodrigo Panosso and Berti, Emanuele and Cardoso, Vitor},
  journal = {Phys. Rev. Lett.},
  volume = {128},
  pages = {111103},
  year = {2022},
  doi = {10.1103/PhysRevLett.128.111103}
}

@article{Konoplya_Zhidenko_2022,
  title = {Solutions of the {E}instein Equations for a Black Hole Surrounded by a Galactic Halo},
  author = {Konoplya, R. A. and Zhidenko, A.},
  journal = {Astrophys. J.},
  volume = {933},
  pages = {166},
  year = {2022},
  doi = {10.3847/1538-4357/ac76bc}
}

@article{Figueiredo_2023,
  title = {Black holes surrounded by generic dark matter profiles: Appearance and gravitational-wave emission},
  author = {Figueiredo, Enzo and Maselli, Andrea and Cardoso, Vitor},
  journal = {Phys. Rev. D},
  volume = {107},
  pages = {104033},
  year = {2023},
  doi = {10.1103/PhysRevD.107.104033}
}

@article{Malik_2026,
  title = {Long-lived quasinormal modes and grey-body factors of supermassive black holes with a dark matter halo},
  author = {Malik, Zainab},
  journal = {Astrophysics},
  year = {2026},
  doi = {10.1007/s10511-026-09954-w},
  eprint = {2511.12335},
  archivePrefix = {arXiv}
}

@article{Yang_2026,
  title = {Ringdown of a black hole sourced by a {B}urkert-density effective anisotropic source},
  author = {Yang, Yi and Lambiase, Gaetano and {\"O}vg{\"u}n, Ali and Liu, Dong and Long, Zheng-Wen},
  journal = {Phys. Rev. D},
  volume = {114},
  pages = {023051},
  year = {2026},
  doi = {10.1103/g39l-hnjp},
  eprint = {2511.07858},
  archivePrefix = {arXiv}
}

@misc{Liang_2026,
  title = {Ringdown Signatures of {D}ehnen Dark Matter Halos: Fluid Modes and Detectability with Space-Based Detectors},
  author = {Liang, Manjia and Du, Minghui and Diao, Qing and Liang, Bo and Luo, Ziren and Xu, Peng and Qian, Wei-Liang and Tinto, Massimo},
  year = {2026},
  eprint = {2605.19121},
  archivePrefix = {arXiv},
  primaryClass = {gr-qc}
}

@article{Lutfuoglu_2026,
  title = {Ringing regularity: Gravitational perturbations and quasinormal modes of {E}inasto-supported black holes},
  author = {L{\"u}tf{\"u}o{\u{g}}lu, Bekir Can and Rayimbaev, Javlon and Murodov, Sardor and Abdullaev, Mardon and Akhmedov, Munisbek},
  journal = {Ann. Phys.},
  volume = {494},
  pages = {170664},
  year = {2026},
  doi = {10.1016/j.aop.2026.170664},
  eprint = {2602.20601},
  archivePrefix = {arXiv}
}

@article{Hernquist_1990,
  title = {An analytical model for spherical galaxies and bulges},
  author = {Hernquist, Lars},
  journal = {Astrophys. J.},
  volume = {356},
  pages = {359},
  year = {1990},
  doi = {10.1086/168845}
}

@article{Gondolo_Silk_1999,
  title = {Dark Matter Annihilation at the Galactic Center},
  author = {Gondolo, Paolo and Silk, Joseph},
  journal = {Phys. Rev. Lett.},
  volume = {83},
  pages = {1719},
  year = {1999},
  doi = {10.1103/PhysRevLett.83.1719}
}

@article{Sadeghian_2013,
  title = {Dark-matter distributions around massive black holes: A general relativistic analysis},
  author = {Sadeghian, Laleh and Ferrer, Francesc and Will, Clifford M.},
  journal = {Phys. Rev. D},
  volume = {88},
  pages = {063522},
  year = {2013},
  doi = {10.1103/PhysRevD.88.063522}
}

@article{Reitze_2019,
  title = {Cosmic Explorer: The {U.S.} Contribution to Gravitational-Wave Astronomy beyond {LIGO}},
  author = {Reitze, David and Adhikari, Rana X. and Ballmer, Stefan and Barish, Barry and Barsotti, Lisa and others},
  journal = {Bull. Am. Astron. Soc.},
  volume = {51},
  number = {7},
  pages = {035},
  year = {2019},
  eprint = {1907.04833},
  archivePrefix = {arXiv}
}

@misc{Evans_2021,
  title = {A Horizon Study for {C}osmic {E}xplorer: Science, Observatories, and Community},
  author = {Evans, Matthew and Adhikari, Rana X. and Afle, Chaitanya and Ballmer, Stefan W. and Biscoveanu, Sylvia and others},
  year = {2021},
  eprint = {2109.09882},
  archivePrefix = {arXiv},
  primaryClass = {astro-ph.IM}
}

@article{Punturo_2010,
  title = {The {E}instein {T}elescope: a third-generation gravitational wave observatory},
  author = {Punturo, M. and others},
  journal = {Class. Quant. Grav.},
  volume = {27},
  pages = {194002},
  year = {2010},
  doi = {10.1088/0264-9381/27/19/194002}
}

@article{Berti_Cardoso_2006,
  title = {Quasinormal ringing of {K}err black holes: The excitation factors},
  author = {Berti, Emanuele and Cardoso, Vitor},
  journal = {Phys. Rev. D},
  volume = {74},
  pages = {104020},
  year = {2006},
  doi = {10.1103/PhysRevD.74.104020}
}

@article{Begelman_Dexter_2026,
  title = {Little Red Dots as Late-stage Quasi-stars},
  author = {Begelman, Mitchell C. and Dexter, Jason},
  journal = {Astrophys. J.},
  volume = {996},
  pages = {48},
  year = {2026},
  doi = {10.3847/1538-4357/ae274a},
  eprint = {2507.09085},
  archivePrefix = {arXiv}
}

@article{Regge:1957td,
  title = {Stability of a {Schwarzschild} Singularity},
  author = {Regge, Tullio and Wheeler, John A.},
  journal = {Phys. Rev.},
  volume = {108},
  pages = {1063},
  year = {1957},
  doi = {10.1103/PhysRev.108.1063}
}

@article{Konoplya:2011qq,
    author = "Konoplya, R. A. and Zhidenko, A.",
    title = "{Quasinormal modes of black holes: From astrophysics to string theory}",
    eprint = "1102.4014",
    archivePrefix = "arXiv",
    primaryClass = "gr-qc",
    doi = "10.1103/RevModPhys.83.793",
    journal = "Rev. Mod. Phys.",
    volume = "83",
    pages = "793--836",
    year = "2011"
}

@article{Kokkotas:1999bd,
    author = "Kokkotas, Kostas D. and Schmidt, Bernd G.",
    title = "{Quasinormal modes of stars and black holes}",
    eprint = "gr-qc/9909058",
    archivePrefix = "arXiv",
    doi = "10.12942/lrr-1999-2",
    journal = "Living Rev. Rel.",
    volume = "2",
    pages = "2",
    year = "1999"
}

@article{Dreyer:2003bv,
    author = "Dreyer, Olaf and Kelly, Bernard J. and Krishnan, Badri and Finn, Lee Samuel and Garrison, David and Lopez-Aleman, Ramon",
    title = "{Black hole spectroscopy: Testing general relativity through gravitational wave observations}",
    eprint = "gr-qc/0309007",
    archivePrefix = "arXiv",
    doi = "10.1088/0264-9381/21/4/003",
    journal = "Class. Quant. Grav.",
    volume = "21",
    pages = "787--804",
    year = "2004"
}

@article{Jaramillo:2021tmt,
    author = "Jaramillo, Jos{\'e} Luis and Panosso Macedo, Rodrigo and Sheikh, Lamis Al",
    title = "{Gravitational Wave Signatures of Black Hole Quasinormal Mode Instability}",
    eprint = "2105.03451",
    archivePrefix = "arXiv",
    primaryClass = "gr-qc",
    doi = "10.1103/PhysRevLett.128.211102",
    journal = "Phys. Rev. Lett.",
    volume = "128",
    number = "21",
    pages = "211102",
    year = "2022"
}

@article{Berti:2022xfj,
    author = "Berti, Emanuele and Cardoso, Vitor and Cheung, Mark Ho-Yeuk and Di Filippo, Francesco and Duque, Francisco and Martens, Paul and Mukohyama, Shinji",
    title = "{Stability of the fundamental quasinormal mode in time-domain observations against small perturbations}",
    eprint = "2205.08547",
    archivePrefix = "arXiv",
    primaryClass = "gr-qc",
    doi = "10.1103/PhysRevD.106.084011",
    journal = "Phys. Rev. D",
    volume = "106",
    number = "8",
    pages = "084011",
    year = "2022"
}

@article{Cardoso:2022whc,
    author = "Cardoso, Vitor and Destounis, Kyriakos and Duque, Francisco and Panosso Macedo, Rodrigo and Maselli, Andrea",
    title = "{Gravitational Waves from Extreme-Mass-Ratio Systems in Astrophysical Environments}",
    eprint = "2210.01133",
    archivePrefix = "arXiv",
    primaryClass = "gr-qc",
    doi = "10.1103/PhysRevLett.129.241103",
    journal = "Phys. Rev. Lett.",
    volume = "129",
    number = "24",
    pages = "241103",
    year = "2022"
}

@article{Macedo:2013qea,
    author = "Macedo, Caio F. B. and Pani, Paolo and Cardoso, Vitor and Crispino, Lu{\'\i}s C. B.",
    title = "{Into the lair: gravitational-wave signatures of dark matter}",
    eprint = "1302.2646",
    archivePrefix = "arXiv",
    primaryClass = "gr-qc",
    doi = "10.1088/0004-637X/774/1/48",
    journal = "Astrophys. J.",
    volume = "774",
    pages = "48",
    year = "2013"
}

@article{Eda:2013gg,
    author = "Eda, Kazunari and Itoh, Yousuke and Kuroyanagi, Sachiko and Silk, Joseph",
    title = "{New Probe of Dark-Matter Properties: Gravitational Waves from an Intermediate-Mass Black Hole Embedded in a Dark-Matter Minispike}",
    eprint = "1301.5971",
    archivePrefix = "arXiv",
    primaryClass = "gr-qc",
    doi = "10.1103/PhysRevLett.110.221101",
    journal = "Phys. Rev. Lett.",
    volume = "110",
    number = "22",
    pages = "221101",
    year = "2013"
}

@article{Kavanagh:2020cfn,
    author = "Kavanagh, Bradley J. and Nichols, David A. and Bertone, Gianfranco and Gaggero, Daniele",
    title = "{Detecting dark matter around black holes with gravitational waves: Effects of dark-matter dynamics on the gravitational waveform}",
    eprint = "2002.12811",
    archivePrefix = "arXiv",
    primaryClass = "gr-qc",
    doi = "10.1103/PhysRevD.102.083006",
    journal = "Phys. Rev. D",
    volume = "102",
    number = "8",
    pages = "083006",
    year = "2020"
}

@article{Speeney:2022ryg,
    author = "Speeney, Nicholas and Antonelli, Andrea and Baibhav, Vishal and Berti, Emanuele",
    title = "{Impact of relativistic corrections on the detectability of dark-matter spikes with gravitational waves}",
    eprint = "2204.12508",
    archivePrefix = "arXiv",
    primaryClass = "gr-qc",
    doi = "10.1103/PhysRevD.106.044027",
    journal = "Phys. Rev. D",
    volume = "106",
    number = "4",
    pages = "044027",
    year = "2022"
}

@article{Ullio:2001fb,
    author = "Ullio, Piero and Zhao, HongSheng and Kamionkowski, Marc",
    title = "{A Dark matter spike at the galactic center?}",
    eprint = "astro-ph/0101481",
    archivePrefix = "arXiv",
    doi = "10.1103/PhysRevD.64.043504",
    journal = "Phys. Rev. D",
    volume = "64",
    pages = "043504",
    year = "2001"
}

@article{Merritt:2002vj,
    author = "Merritt, David and Milosavljevic, Milos and Verde, Licia and Jimenez, Raul",
    title = "{Dark matter spikes and annihilation radiation from the galactic center}",
    eprint = "astro-ph/0201376",
    archivePrefix = "arXiv",
    reportNumber = "RUTGERS-AP-337",
    doi = "10.1103/PhysRevLett.88.191301",
    journal = "Phys. Rev. Lett.",
    volume = "88",
    pages = "191301",
    year = "2002"
}

@article{Ferrer:2017xwm,
    author = "Ferrer, Francesc and da Rosa, Augusto Medeiros and Will, Clifford M.",
    title = "{Dark matter spikes in the vicinity of Kerr black holes}",
    eprint = "1707.06302",
    archivePrefix = "arXiv",
    primaryClass = "astro-ph.CO",
    doi = "10.1103/PhysRevD.96.083014",
    journal = "Phys. Rev. D",
    volume = "96",
    number = "8",
    pages = "083014",
    year = "2017"
}

@article{Bertone:2019irm,
    author = "Bertone, Gianfranco and others",
    title = "{Gravitational wave probes of dark matter: challenges and opportunities}",
    eprint = "1907.10610",
    archivePrefix = "arXiv",
    primaryClass = "astro-ph.CO",
    doi = "10.21468/SciPostPhysCore.3.2.007",
    journal = "SciPost Phys. Core",
    volume = "3",
    pages = "007",
    year = "2020"
}

@article{Destounis:2022obl,
    author = "Destounis, Kyriakos and Kulathingal, Arun and Kokkotas, Kostas D. and Papadopoulos, Georgios O.",
    title = "{Gravitational-wave imprints of compact and galactic-scale environments in extreme-mass-ratio binaries}",
    eprint = "2210.09357",
    archivePrefix = "arXiv",
    primaryClass = "gr-qc",
    doi = "10.1103/PhysRevD.107.084027",
    journal = "Phys. Rev. D",
    volume = "107",
    number = "8",
    pages = "084027",
    year = "2023"
}

@article{Konoplya:2021ube,
    author = "Konoplya, R. A.",
    title = "{Black holes in galactic centers: Quasinormal ringing, grey-body factors and Unruh temperature}",
    eprint = "2109.01640",
    archivePrefix = "arXiv",
    primaryClass = "gr-qc",
    doi = "10.1016/j.physletb.2021.136734",
    journal = "Phys. Lett. B",
    volume = "823",
    pages = "136734",
    year = "2021"
}

@article{Reynolds:2020jwt,
    author = "Reynolds, Christopher S.",
    title = "{Observational Constraints on Black Hole Spin}",
    eprint = "2011.08948",
    archivePrefix = "arXiv",
    primaryClass = "astro-ph.HE",
    doi = "10.1146/annurev-astro-112420-035022",
    journal = "Ann. Rev. Astron. Astrophys.",
    volume = "59",
    pages = "117--154",
    year = "2021"
}

@article{Bambi:2020jpe,
    author = "Bambi, Cosimo and others",
    title = "{Towards Precision Measurements of Accreting Black Holes Using X-Ray Reflection Spectroscopy}",
    eprint = "2011.04792",
    archivePrefix = "arXiv",
    primaryClass = "astro-ph.HE",
    doi = "10.1007/s11214-021-00841-8",
    journal = "Space Sci. Rev.",
    volume = "217",
    number = "5",
    pages = "65",
    year = "2021"
}

@article{Jusufi:2019ltj,
    author = "Jusufi, Kimet",
    title = "{Quasinormal Modes of Black Holes Surrounded by Dark Matter and Their Connection with the Shadow Radius}",
    eprint = "1912.13320",
    archivePrefix = "arXiv",
    primaryClass = "gr-qc",
    doi = "10.1103/PhysRevD.101.084055",
    journal = "Phys. Rev. D",
    volume = "101",
    number = "8",
    pages = "084055",
    year = "2020"
}

@article{Liu:2022ygf,
    author = {Liu, Dong and Yang, Yi and {\"O}vg{\"u}n, Ali and Long, Zheng-Wen and Xu, Zhaoyi},
    title = "{Gravitational ringing and superradiant instabilities of the Kerr-like black holes in a dark matter halo}",
    eprint = "2204.11563",
    archivePrefix = "arXiv",
    primaryClass = "gr-qc",
    doi = "10.1140/epjc/s10052-023-11739-w",
    journal = "Eur. Phys. J. C",
    volume = "83",
    number = "7",
    pages = "565",
    year = "2023"
}

@article{Liu:2024xcd,
    author = "Liu, Dong and Yang, Yi and Long, Zheng-Wen",
    title = "{Probing black holes in a dark matter spike of M87 using quasinormal modes}",
    eprint = "2401.09182",
    archivePrefix = "arXiv",
    primaryClass = "gr-qc",
    doi = "10.1140/epjc/s10052-024-13096-8",
    journal = "Eur. Phys. J. C",
    volume = "84",
    number = "7",
    pages = "731",
    year = "2024"
}

@article{Daghigh:2022pcr,
    author = "Daghigh, Ramin G. and Kunstatter, Gabor",
    title = "{Spacetime Metrics and Ringdown Waveforms for Galactic Black Holes Surrounded by a Dark Matter Spike}",
    eprint = "2206.04195",
    archivePrefix = "arXiv",
    primaryClass = "astro-ph.GA",
    doi = "10.3847/1538-4357/ac940b",
    journal = "Astrophys. J.",
    volume = "940",
    number = "1",
    pages = "33",
    year = "2022",
    note = "[Erratum: Astrophys.J. 963, 167 (2024)]"
}

@article{Daghigh:2023ixh,
    author = "Daghigh, Ramin G. and Kunstatter, Gabor",
    title = "{Effect of dark matter on galactic black hole ringdown waveforms and shadows}",
    eprint = "2308.15682",
    archivePrefix = "arXiv",
    primaryClass = "gr-qc",
    doi = "10.1103/PhysRevD.109.083004",
    journal = "Phys. Rev. D",
    volume = "109",
    number = "8",
    pages = "083004",
    year = "2024"
}

@misc{Liu:2025otw,
    author = "Liu, Dong and Yang, Yi and Long, Zheng-wen",
    title = "{Black holes surrounded by dark matter spike: Spacetime metrics and gravitational wave ringdown waveforms}",
    eprint = "2501.12213",
    archivePrefix = "arXiv",
    primaryClass = "gr-qc",
    month = "1",
    year = "2025"
}

@article{Bhowmik:2026owi,
    author = "Bhowmik, Arkadip and Chowdhury, Avijit and Chakrabarti, Sayan",
    title = "{Ringdown and tide: Fingerprints of dark matter halo profiles}",
    eprint = "2608.07678",
    archivePrefix = "arXiv",
    primaryClass = "gr-qc",
    doi = "10.1103/mvys-wjf4",
    journal = "Phys. Rev. D",
    volume = "114",
    number = "8",
    pages = "084070",
    year = "2026"
}

@article{Maeda:2024tsg,
    author = "Maeda, Kei-ichi and Cardoso, Vitor and Wang, Anzhong",
    title = "{Einstein cluster as central spiky distribution of galactic dark matter}",
    eprint = "2410.04175",
    archivePrefix = "arXiv",
    primaryClass = "gr-qc",
    doi = "10.1103/PhysRevD.111.044060",
    journal = "Phys. Rev. D",
    volume = "111",
    number = "4",
    pages = "044060",
    year = "2025"
}

@misc{Fernandes:2025lon,
    author = "Fernandes, Pedro G. S. and Cardoso, Vitor",
    title = "{Dark matter and modified gravity: Einstein clusters from a non-minimally coupled vector field}",
    eprint = "2505.00563",
    archivePrefix = "arXiv",
    primaryClass = "gr-qc",
    month = "5",
    year = "2025"
}

@misc{Destounis_2026,
      title={Ringdown of rotating black holes in dark matter halos: Spin dependence and redshift}, 
      author={Kyriakos Destounis and Pedro G. S. Fernandes},
      year={2026},
      eprint={2612.00136},
      archivePrefix={arXiv},
      primaryClass={gr-qc},
      url={https://arxiv.org/abs/2612.00136}, 
}

@misc{Destounis:2026bkj,
    author = "Destounis, Kyriakos",
    title = "{Gravitational ringdown of slowly rotating black holes in matter halos: Fluid response, redshift and parity splitting}",
    eprint = "2612.04500",
    archivePrefix = "arXiv",
    primaryClass = "gr-qc",
    month = "12",
    year = "2026"
}

@misc{Li_2026c,
      title={Modeling extreme mass-ratio inspirals in astrophysical and dark-matter environments}, 
      author={Dongjun Li and Hao-Jui Kuan and Colin Weller and Chaoyi Yang and Kelvin Ka-Ho Lam and Patrick Bourg and Adrian Ka-Wai Chung and Yanbei Chen and Nicolás Yunes and Huan Yang},
      year={2026},
      eprint={2610.22480},
      archivePrefix={arXiv},
      primaryClass={gr-qc},
      url={https://arxiv.org/abs/2610.22480}, 
}

@article{Smarr_1973,
  title = {Mass Formula for Kerr Black Holes},
  author = {Smarr, Larry},
  journal = {Phys. Rev. Lett.},
  volume = {30},
  issue = {2},
  pages = {71--73},
  numpages = {0},
  year = {1973},
  month = {Jan},
  publisher = {American Physical Society},
  doi = {10.1103/PhysRevLett.30.71},
  url = {https://link.aps.org/doi/10.1103/PhysRevLett.30.71}
}

@article{ADM_1959,
  title = {Dynamical Structure and Definition of Energy in General Relativity},
  author = {Arnowitt, R. and Deser, S. and Misner, C. W.},
  journal = {Phys. Rev.},
  volume = {116},
  issue = {5},
  pages = {1322--1330},
  numpages = {0},
  year = {1959},
  month = {Dec},
  publisher = {American Physical Society},
  doi = {10.1103/PhysRev.116.1322},
  url = {https://link.aps.org/doi/10.1103/PhysRev.116.1322}
}
\onecolumngrid
\appendix*
\section*{Supplementary Materials}
\twocolumngrid

\setcounter{equation}{0}
This Supplemental Material describes the methods used to compute the quasinormal modes reported in the main text and assesses their accuracy and limitations.
We first describe the background spacetimes and how they are supplied to the mode solver.
We then present the perturbation equations, including the matter response, and the numerical method used to solve them.
Finally, we report the convergence tests, error budget, and benchmark comparisons used to validate the calculations.

\section*{Conventions}

We set $G=c=1$ and express physical masses and lengths in units of the black-hole Smarr mass,
\begin{equation}
\MBH=\frac{\kappa A_H}{4\pi}+2\Omega_H J,
\end{equation}
where $\kappa$, $A_H$, $\Omega_H$, and $J$ denote the surface gravity, horizon area, angular velocity, and angular momentum, respectively.
We distinguish the total ADM mass $M$ from the black-hole mass $\MBH$, and define the halo mass and compactness as
\begin{equation}
M_{\rm halo}=M-\MBH,\qquad
\mathcal C=\frac{M_{\rm halo}}{a_0},
\end{equation}
where $a_0$ is the scale radius of the prescribed Hernquist-type density profile.
The mass parameter $M_h$ of the density profile in Eq.~\eqref{eq:profile} is an input of the background solver and is distinct from $M_{\rm halo}$. The dimensionless black-hole spin is $\chi_{\rm BH}=J/\MBH^2$. As in the Letter, the total shift of the fundamental mode against a Kerr BH with the same $\MBH$ and $J$ is $\Delta_{220}=\MBH\,\omega_{220}/\omega_{\rm Kerr}(\chi_{\rm BH})-1$, with $\omega_{\rm Kerr}$ the Kerr frequency at unit mass.

We assume metric and fluid perturbations proportional to $e^{-i\omega t+im\phi}$, so for QNMs $\mathrm{Im}(\omega)<0$.
We use $\chi=\cos\theta$, while dimensionless spins are denoted by $\chi_{\rm BH}$ and $\chiloc$.
The background solver adopts the metric signature $(-,+,+,+)$, whereas the perturbation solver, based on METRICS~\cite{Chung_2023, Chung_2024}, uses $(+,-,-,-)$.
The corresponding signature conversion is performed when importing the background solution.

\section*{The background spacetime}

\subsection*{Energy-momentum tensor}

We approximate the halo as an Einstein cluster~\cite{Einstein_1939}, an anisotropic fluid with no radial pressure. 
In the signature $(-,+,+,+)$, its stress-energy tensor is
\begin{equation}\label{eq:Tmunu}
\begin{split}
T^\mu{}_\nu = &  (\varepsilon+p_\theta)\,u^\mu u_\nu+p_\theta\,\delta^\mu{}_\nu\\
& -p_\theta\,k^\mu k_\nu+(p_\phi-p_\theta)\,s^\mu s_\nu,
\end{split}
\end{equation}
where $u^\mu$ is the four-velocity of the ZAMOs, and $k^\mu$ and $s^\mu$ are unit vectors in the radial and azimuthal directions, respectively.
These three vectors are mutually orthogonal.
The radial pressure is zero, and the two tangential pressures, $p_\theta$ and $p_\phi$, are determined from the Einstein equations once the energy density is specified.
Because the fluid co-rotates with the ZAMOs, it carries no angular momentum, so the total angular momentum of the spacetime equals that of the black hole~\cite{Fernandes_2025}.

Following Ref.~\cite{Fernandes_2025}, the energy density is prescribed as a function of the quasi-isotropic radius $\tilde r$,
\begin{equation}\label{eq:profile}
\varepsilon(\tilde r)=
\frac{M_h(a_0+r_H)(\tilde r-r_H)^2}
{2\pi\tilde r^3(\tilde r+a_0)^3b(\tilde r)^5},
\end{equation}
where $r_H$ is the coordinate radius of the horizon and $b(\tilde r)$ is the conformal factor of the static, spherically symmetric black-hole--halo solution, known in closed form from the Supplemental Material of Ref.~\cite{Fernandes_2025},
\begin{equation}\label{eq:b}
b(\tilde r)=1+\frac{r_H}{\tilde r}+\frac{M_h(a_0+r_H)}{2a_0^4}\,\mathcal{B}(\tilde r),
\end{equation}
with
\begin{equation}
\begin{split}
\mathcal{B}={}&\frac{a_0\left[a_0^2(\tilde r+r_H)+a_0r_H(3\tilde r+11r_H)+12r_H^2\tilde r\right]}{\tilde r(\tilde r+a_0)}\\
&+\frac{2r_H^2(a_0+3r_H)}{\tilde r}\ln\frac{r_H}{a_0+r_H}\\
&+2r_H\left(2a_0+3r_H+\frac{a_0r_H}{\tilde r}\right)\ln\frac{\tilde r}{\tilde r+a_0}.
\end{split}
\end{equation}
The parameter $M_h$ is the mass of the halo in the absence of the BH. For $r_H\to0$ the conformal factor becomes $b=1+M_h/[2(\tilde r+a_0)]$, so $\varepsilon\,b^5$ is the Hernquist profile~\cite{Hernquist_1990} of mass $M_h$ and scale radius $a_0$, and the ADM mass of the halo is exactly $M_h$. With the BH present, the profile is modified near the horizon, and $M_h$ differs from the halo mass $\Mh=M-\MBH$ measured at infinity. We use $M_h$ only as an input to the solver, which works in units with $r_H=1/2$, and all halo masses quoted in this work are $\Mh$ in units of $\MBH$.
We refer to this density profile as undepleted because it remains nonzero at every finite radius outside the horizon, including the light-ring region.
However, the interpretation of an Einstein cluster as a distribution of massive particles breaks down inside the relevant light rings, as the circular trajectories required by the model cease to be timelike.
The undepleted profile therefore represents a formal extension of the matter distribution into this region.

To avoid extending the Einstein-cluster matter distribution into regions where the corresponding circular timelike geodesics do not exist, we introduce a cutoff in the energy-density profile.
Specifically, we multiply the original profile by $(1-\tilde r_{\rm cut}/\tilde r)^p$ for $\tilde r>\tilde r_{\rm cut}$ and set it to zero for $\tilde r\leq\tilde r_{\rm cut}$. 
We choose $\tilde r_{\rm cut}$ just outside the counter-rotating light ring, so that both light rings lie in the matter-free region. We refer to the resulting profiles as depleted halos. For the rotating depleted halos we use $p=12$. The depleted halos enter only the estimate of the Letter for a halo with an empty LR, and all ladders of Table~\ref{tab:ladders} are undepleted.

\subsection*{Ansatz of the background spacetime}

The background spacetimes are stationary and axisymmetric solutions of the Einstein equations with the stress-energy tensor of Eq.~\eqref{eq:Tmunu}.
We adopt the quasi-isotropic metric ansatz of Refs.~\cite{Fernandes_2023, Fernandes_2025},
\begin{equation}\label{eq:bgmetric}
\begin{split}
ds^2={}&-f\,\frac{N_-^2}{N_+^2}\,dt^2
+\frac{g}{f}\,N_+^4
\Big[h\left(d\tilde r^2+\tilde r^2d\theta^2\right)\\
&+\tilde r^2\sin^2\theta\,(d\phi-\varpi\,dt)^2\Big],
\qquad
N_\pm=1\pm\frac{r_H}{\tilde r}.
\end{split}
\end{equation}
The metric functions $f$, $g$, $h$, and $W=\varpi\tilde r^2$ depend on $\tilde r$ and $\theta$.
We expand each function in a Chebyshev--Fourier series,
\begin{equation}
F(x,\theta)=\sum_{n,j}c_{nj}^{(F)}T_n(x)\cos(2j\theta),
\qquad F\in\{f,g,h,W\},
\end{equation}
where $T_n(x)$ denotes the $n$-th Chebyshev polynomial.
The coordinate transformation $x=1-2r_H/\tilde r$ maps the radial domain $\tilde r\in[r_H,\infty)$ onto $x\in[-1,1]$, with the horizon at $x=-1$ and spatial infinity at $x=1$.
The angular basis enforces reflection symmetry about the equatorial plane.
The background solver also determines two auxiliary matter fields, $T$ and $U$, together with the metric functions.
We solve the resulting collocation equations using Newton's method in double-double arithmetic, with a solution-update tolerance of $10^{-22}$, following Refs.~\cite{Fernandes_2023, Fernandes_2025}.

We assess the background solutions using two consistency checks. 
For a stationary, asymptotically flat solution of the Einstein equations, the ADM and Komar masses evaluated at spatial infinity must agree. 
We therefore monitor
\begin{equation}
\delta_M=\frac{M_{\rm ADM}}{M_{\rm Komar}}-1.
\end{equation}
The zeroth law of black-hole mechanics requires the surface gravity to be constant on a regular stationary Killing horizon. 
We monitor its relative difference between the pole and the equator,
\begin{equation}
\delta_\kappa=\frac{\kappa(0)}{\kappa(\pi/2)}-1.
\end{equation}
Both quantities should vanish for an exact solution satisfying these conditions. 
In constructing the fixed-spin background sequences, we accept a numerically converged solution only if $|\delta_M|$ and $|\delta_\kappa|$ are both below $10^{-4}$.
If a continuation step fails, we insert an intermediate value of the input halo mass parameter $M_h$ before retrying, allowing at most four consecutive failures.

\subsection*{Halos at fixed black-hole spins.}

The spin parameter that the solver takes as input is $J/M^2$, with $M$ the total mass. With $\Mh=M-\MBH$, the BH's spin is then exactly
\begin{equation}\label{eq:chi_BH}
\chi_{\rm BH}=\frac{J}{\MBH^2}=\frac{J}{M^2}\left(1+\frac{\Mh}{\MBH}\right)^2 ,
\end{equation}
so at a fixed input $J/M^2$ the spin $\chi_{\rm BH}$ grows as the halo is added, and the input must be lowered at each step to keep the spin fixed. 
To construct sequences of black-hole--halo backgrounds at a fixed target spin $\chi_{\rm BH}$, which we call ladders, we gradually increase $M_h$, starting from the Kerr solution.
At each step, we estimate the solver input $J/M^2$ from the last accepted solution using Eq.~\eqref{eq:chi_BH}.
We then solve the field equations, measure the resulting $\chi_{\rm BH}$, and adjust the input using the secant method until $|\chi_{\rm BH}-\chi_{\rm target}|$ falls below a prescribed tolerance.
The two undepleted ladders used to determine the weak-halo scaling in the Letter have a spin tolerance of $10^{-3}$, while the spin sweep uses $10^{-2}$. 
The measured value of $\chi_{\rm BH}$ for each background is used in the subsequent analysis. Table~\ref{tab:ladders} lists the ladders.

\begin{table}[t]
\caption{The halo sequences. Each row is a ladder of undepleted halos around a BH of fixed spin, computed at $N_x=200$ and $N_y=6$. The eight halos of the spin sweep at $\chi_{\rm BH}=0.7$ and $0.8$ are computed at $N_x=260$. The scale $a_0$ drifts slightly along a ladder because it is fixed in the units of the solver, not in units of $\MBH$. The halos with $\Mh\approx0.1\,\MBH$ are too light to resolve the remainder, so at $\chi_{\rm BH}=0.3$ and $0.5$ they were not run through the mode solver and enter only the redshift factors.}
\label{tab:ladders}
\begin{ruledtabular}
\begin{tabular}{llll}
$\chi_{\rm BH}$ & $a_0/\MBH$ & $\Mh/\MBH$ & use \\
\hline
$0.40$ & $92$--$95$ & $9\times10^{-4}$--$9.5$, 9 halos & light-halo limit \\
$0.80$ & $60$--$76$ & $6\times10^{-4}$--$7.7$, 9 halos & light-halo limit \\
$0.1$--$0.9$ & $100$--$154$ & $\approx0.1$, $1$, $3$, $10$--$15$ & spin sweep \\
$0.4$ & $300$--$309$ & $0.3$, $3.0$, $9.1$, $31$ & redshift factors only \\
$0.8$ & $300$--$345$ & $0.3$--$19$, 6 halos & not used \\
\end{tabular}
\end{ruledtabular}
\end{table}

All ladders use $N_x=200$ radial and $N_y=6$ angular modes, except the eight halos of the spin sweep at $\chi_{\rm BH}=0.7$ and $0.8$, which use $N_x=260$. The mode calculation places strong demands on the background, for two reasons. The perturbation equations use up to third derivatives of the metric next to the horizon, and the remainder that we want to resolve is at most $10^{-3}$ of the frequency and falls in proportion to the halo mass.

\begin{figure*}[t]
\includegraphics[width=\textwidth]{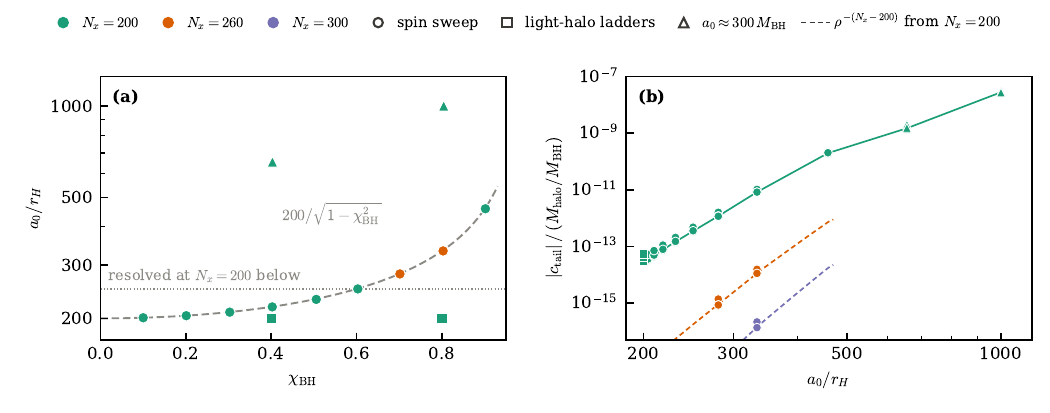}
\caption{Background resolution. (a) The ratio $a_0/r_H$ of the halo scale to the coordinate radius of the horizon for every ladder, coloured by the largest $N_x$ used on it. Along the spin sweep, it follows $200/\sqrt{1-\chi_{\rm BH}^2}$, because $a_0$ is fixed in the units of the solver. The halos below the dotted line are resolved at $N_x=200$. (b) The largest of the last 20 radial Chebyshev coefficients of the metric functions, $|c_{\rm tail}|$, per unit halo mass. The dashed lines scale the $N_x=200$ trend by $\rho^{-(N_x-200)}$, with $\rho=x_p+\sqrt{x_p^2-1}$ and $x_p=1+2r_H/a_0$ the position of the pole of the density profile, and they reproduce the refined backgrounds to about $10\%$.}
\label{fig:bgres}
\end{figure*}

Each metric function is expanded as $\sum_{n,j}c_{nj}\,T_n(x)\cos(2j\theta)$ with $x=1-2r_H/\tilde r$. For the vacuum part of the solution, the radial coefficients fall off quickly with $n$. The halo's contribution falls off only geometrically, because the profile of Eq.~\eqref{eq:profile} has a pole at $\tilde r=-a_0$, which lies a distance $2r_H/a_0$ beyond the end of the interval at $x=1$. The rate of this decay is set by the ratio $a_0/r_H$ of the halo scale to the coordinate radius of the horizon, and we take the size of the last radial coefficients, with $n$ close to $N_x$, as the truncation error of the background. The light-halo ladders have $a_0/r_H=200$. Along the spin sweep,p $a_0$ is fixed in the units of the solver while the coordinate radius of the horizon shrinks with the spin, so $a_0/r_H=200/\sqrt{1-\chi_{\rm BH}^2}$ grows from $201$ at $\chi_{\rm BH}=0.1$ to $459$ at $0.9$, as Fig.~\ref{fig:bgres}(a) shows. The last coefficients grow with $a_0/r_H$ and in proportion to the halo mass, as Fig.~\ref{fig:bgres}(b) shows. At $N_x=200$ they reach $10^{-14}$ for $a_0/r_H=200$ but level off near $10^{-11}$ at $\chi_{\rm BH}=0.8$, where $a_0/r_H=333$. There, the energy density read from the metric is wrong by up to $1\%$ of its peak at the first grid points outside the horizon. We therefore recompute all eight halos at $\chi_{\rm BH}=0.7$ and $0.8$ at $N_x=260$, starting from their solutions at $N_x=200$, which brings their last coefficients to $2\times10^{-13}$ or below. Scaling the coefficients at $N_x=200$ by $\rho^{-(N_x-200)}$, with $\rho=x_p+\sqrt{x_p^2-1}$ and $x_p=1+2r_H/a_0$ the position of the pole, reproduces those at $N_x=260$ and $300$ to about $10\%$, which confirms that the truncation error comes from this pole.

We measure how strongly the frequency responds to this truncation error by setting the last 20 radial coefficients to zero and repeating the mode solve. The frequency then changes by about $3\times10^5$ times the size of the removed coefficients, consistent with the derivatives of high-order Chebyshev polynomials being largest at $x=-1$, where the horizon lies. A background whose last coefficients are $10^{-12}$ thus leaves an error of about $3\times10^{-7}$ in the frequency. The most sensitive quantity is the rotational imprint of the halo, which we define as the slope $d\omega/d\chi_{\rm BH}$ of the axial-led $(2,2,0)$ mode at $\chi_{\rm BH}\to0$ relative to that of the redshifted local Kerr mode, minus one. For $\Mh\approx10\,\MBH$ and $a_0\approx100\,\MBH$ it is $2.6\times10^{-4}$, and the Hartle--Thorne master equation on the independent static metric gives it exactly. Slopes from rotating backgrounds at $\chi_{\rm BH}=0.058$ and $0.116$ reproduce this value to $5\times10^{-6}$ at $N_x=200$. At $N_x=100$ they scatter by $\pm2\times10^{-4}$, as much as the imprint itself.

The mode frequencies confirm these resolutions. On the $N_x=200$ backgrounds at $\chi_{\rm BH}=0.8$ the polar-led remainder changes by up to $16\%$ between $N_z=40$, $48$ and $56$. At $N_x=260$ it moves by $2$--$8\%$ and then changes by at most about $2\%$ with $N_z$. Refining the two halos with $\Mh\approx1$ and $13\,\MBH$ at $\chi_{\rm BH}=0.8$ further to $N_x=300$ moves their remainder by at most $0.02\%$. At $\chi_{\rm BH}=0.7$ the step from $N_x=200$ to $260$ moves the remainder by at most $0.6\%$, so the halos at lower spin, with $a_0/r_H\leq250$, are resolved at $N_x=200$. The ladder at $\chi_{\rm BH}=0.9$ stays at $N_x=200$ and does not enter the fit of the remainder. Table~\ref{tab:errorbudget} collects these changes.

\sect{From the background solver to METRICS}The solver works in a radial coordinate that is asymptotically areal and reduces to the Boyer--Lindquist radius for Kerr,
\begin{equation}
r=\tilde r\left(1+\frac{r_H}{\tilde r}\right)^2+M-2r_H .
\end{equation}
The horizon is at $r_+=M+2r_H$, and $r-r_+=(\tilde r-r_H)^2/\tilde r$. 
For the Kerr spacetime, this transformation reproduces the Boyer--Lindquist coordinates exactly, and the numerically reconstructed metric agrees with the analytic Kerr metric to approximately $10^{-14}$. 
The coordinate transformation leaves the $(t,\phi)$ block of the metric unchanged and gives
\begin{equation}
\begin{split}
g_{rr} &= g_{\tilde r\tilde r}(\dd \tilde r/\dd r)^2, \\
g_{\chi\chi} &= g_{\theta\theta}/(1-\chi^2). 
\end{split}
\end{equation}
All metric derivatives required by the perturbation equations, up to third order, are obtained by analytically differentiating the spectral expansions and applying the chain rule.
The mass $M$, the surface gravity $\kappa$ and the horizon angular velocity $\Omega_H$ are computed from the series itself.

The background matter fields used in the perturbation equations are reconstructed from the numerical metric by defining $8\pi T^\mu{}_\nu:=G^\mu{}_\nu$.
We then project $T^\mu{}_\nu$ onto the ZAMO frame to obtain $\varepsilon$, $p_\theta$, and $p_\phi$.
By the contracted Bianchi identity, $G^\mu{}_\nu/8\pi$ is covariantly conserved with respect to the numerical metric, $\nabla_\mu G^\mu{}_\nu=0$.
The fluid built from $\varepsilon$, $p_\theta$ and $p_\phi$ omits the radial pressure $G^r{}_r/8\pi$ and the other components that vanish for an exact Einstein cluster, and the background solver makes these zero only to its truncation error. We therefore evaluate $\nabla_\mu T^\mu{}_\nu$ for the fluid that enters the perturbation equations, relative to the largest of its individual terms, on the halos with $\Mh\approx0.6$--$1\,\MBH$ at $\chi_{\rm BH}=0.1$, $0.4$ and $0.8$ and with $\Mh\approx13\,\MBH$ at $\chi_{\rm BH}=0.8$, each at the resolution used for its modes. Wherever the density exceeds $10^{-3}$ of its peak, the polar component is below $5\times10^{-6}$. The radial component is below $10^{-4}$ outside a layer of width $0.005$--$0.014\,r_+$ at the horizon, where the density is less than about a tenth of its peak, and it reaches $10^{-2}$ inside that layer. It comes from the omitted radial pressure, which is at most $3\times10^{-6}$ of the tangential pressures. Restoring that pressure on the halo at $\chi_{\rm BH}=0.4$ lowers the residual at the peak of the density from $3\times10^{-8}$ to $10^{-10}$. The layer is a truncation error of the background. On the halo with $\Mh\approx1\,\MBH$ at $\chi_{\rm BH}=0.8$ it shrinks from $0.6\,r_+$ at $N_x=200$ to $0.014\,r_+$ at $N_x=260$, while the omitted radial pressure falls from $2\times10^{-4}$ to $3\times10^{-6}$ of the tangential pressures. The reconstructed density agrees with the prescribed profile of Eq.~\eqref{eq:profile} to better than $10^{-4}$ in relative terms outside a layer of width $0.009$--$0.025\,r_+$ at the horizon, and to $10^{-3}$ of the peak density everywhere. On the two lightest halos of the spin sweep, with $\Mh\approx0.1\,\MBH$ at $\chi_{\rm BH}=0.7$ and $0.8$, these errors are larger relative to the halo's own matter. There, the polar component stays below $4\times10^{-5}$, the omitted radial pressure below $3\times10^{-5}$ of the tangential pressures, and the density within $3\%$ of its peak, again only in a layer of width up to $0.03\,r_+$ at the horizon. The auxiliary fields stored by the background solver are not the physical pressures.
For the depleted halos, the reconstructed density agrees with the prescribed profile of Eq.~\eqref{eq:profile} outside the cutoff, although the agreement deteriorates near the cutoff.
In regions where the prescribed density vanishes or becomes comparable to numerical reconstruction errors, the matter fields obtained from $G^\mu{}_\nu/8\pi$ can be contaminated by numerical noise.
We therefore set the matter fields used in the perturbation equations to zero wherever the prescribed density falls below $\eta=10^{-6}$ of its peak.
Their derivatives are set to zero with them. On the undepleted halos this removes a layer with $r-r_+<10^{-5}\,r_+$ and the region beyond $140$--$575\,r_+$, and the discarded $G^\mu{}_\nu/8\pi$ is at most $10^{-6}$ of the peak density. Elsewhere the fields and their derivatives are those of $G^\mu{}_\nu/8\pi$, so the mask adds no conservation error. The boundary of the masked region is a surface of constant $r$, and because the radial pressure of an Einstein cluster vanishes, truncating the fluid there requires no surface layer.
For the tested light-halo backgrounds, changing $\eta$ from $10^{-6}$ to $10^{-3}$ changes the mode frequencies by less than $10^{-10}$.
The effect of the remaining errors next to the horizon on the modes is bounded by the refinement of the backgrounds and by the exact static benchmarks described below.

\subsection*{The local Kerr spacetime and the reference mode.}

Near the horizon, the potential of a halo with $a_0\gg\MBH$ is almost uniform. We therefore approximate the near-horizon geometry by a Kerr black hole of mass $\mu$ and dimensionless spin $\chiloc$, subject to a gravitational redshift $e^\Phi$.
The parameters $\mu$, $\chiloc$, and $e^\Phi$ are determined from the horizon quantities $J$, $\Omega_H$, and $\kappa$. With the metric of Eq.~\eqref{eq:bgmetric}, $\Omega_H=\varpi|_{\tilde r=r_H}$ and $\kappa=f/(8r_H\sqrt{gh})|_{\tilde r=r_H}$, both independent of $\theta$ on a regular horizon.
The ratio of the horizon angular velocity to the surface gravity is not affected by a uniform redshift, and for Kerr it is a function of the spin only,
\begin{equation}
\frac{\Omega_H}{\kappa}=\frac{\chiloc}{\sqrt{1-\chiloc^2}} .
\end{equation}
The angular momentum then gives the mass through $J=\mu^2\chiloc$, and the surface gravity gives the redshift through $\kappa=e^\Phi\kappa_{\rm Kerr}(\mu,\chiloc)$, with
\begin{equation}
\kappa_{\rm Kerr}(\mu,\chi)=\frac{\sqrt{1-\chi^2}}{2\mu\left(1+\sqrt{1-\chi^2}\right)}.
\end{equation}
The frequencies of the local Kerr BH depend only on the ratio $e^\Phi/\mu=\kappa/\kappa_{\rm Kerr}(1,\chiloc)$, so the reference mode, the light-ring frequencies and the factors of the fitting formula do not depend on how $\mu$ is defined. The horizon area gives an alternative definition, $A_H=8\pi\mu^2\bigl(1+\sqrt{1-\chiloc^2}\bigr)$, which coincides with the one from $J$ for an exactly redshifted Kerr horizon. For the halos with $\Mh\approx10\,\MBH$ and $a_0\approx100\,\MBH$, the mass from the area exceeds the mass from $J$ by $0.07$--$0.12\%$, which measures the departure of the horizon from Kerr. We use the mass from $J$ throughout.
The relation $\MBH\simeq e^\Phi\mu$ holds to a fractional accuracy of approximately $1.4\times10^{-3}$ for $\Mh\approx10\,\MBH$ and $a_0\approx100\,\MBH$, and more accurately for lighter halos.
Its error decreases in proportion to $\Mh\MBH/a_0^2$.
Combining this relation with $J=\mu^2\chiloc$ gives the relation $\chiloc\simeq e^{2\Phi}\chi_{\rm BH}$ of the Letter.
This relation therefore holds with twice that error.
For the halos of Ref.~\cite{Fernandes_2025} with $\Mh\approx10\,\MBH$ and $a_0\approx100\,\MBH$, the redshifted local Kerr model reproduces the angular frequencies of both light rings reported in their Table~I to within $0.04$--$0.13\%$ for $\chi_{\rm BH}\leq0.9$.
This comparison is the same for either definition of $\mu$. 

The reference does depend on how the redshift and the local spin are read off the horizon. Reference~\cite{Destounis_2026} takes the local Kerr mass from the horizon area and $J$, $M_{\rm K}^2=A_H/16\pi+4\pi J^2/A_H$, evaluates the Kerr spectrum at the spin $J/M_{\rm K}^2$ and scales it by $(\MBH/M_{\rm K})^2$, which assumes $\MBH=e^\Phi M_{\rm K}$ instead of measuring the redshift through $\kappa$. For an exactly redshifted Kerr horizon,n the two references coincide. On our halos with $\mathcal{C}=0.01$ they differ by $5\%$ of the remainder at $\chi_{\rm BH}=0.1$ and by $1.6$ times the remainder at $\chi_{\rm BH}=0.8$. Measured against the area-based reference, the axial-led coefficient $k$ at $\mathcal{C}=0.01$ is about $5\%$ larger at $\chi_{\rm BH}=0.1$ but $2.6$ times larger in magnitude at $0.8$, $2.25+0.66i$ instead of $0.85+0.32i$. Its magnitude also changes by up to a quarter between $\mathcal{C}=0.01$ and $0.1$, against at most $7\%$ for the reference built from $\kappa$ and $\Omega_H$. The difference between the two parity sectors, which measures the breaking of isospectrality, is the same for both references. The reference built from $\kappa$ and $\Omega_H$ therefore isolates the contribution of the LR more cleanly, and we use it throughout.
\begin{figure*}[t]
\includegraphics[width=\textwidth]{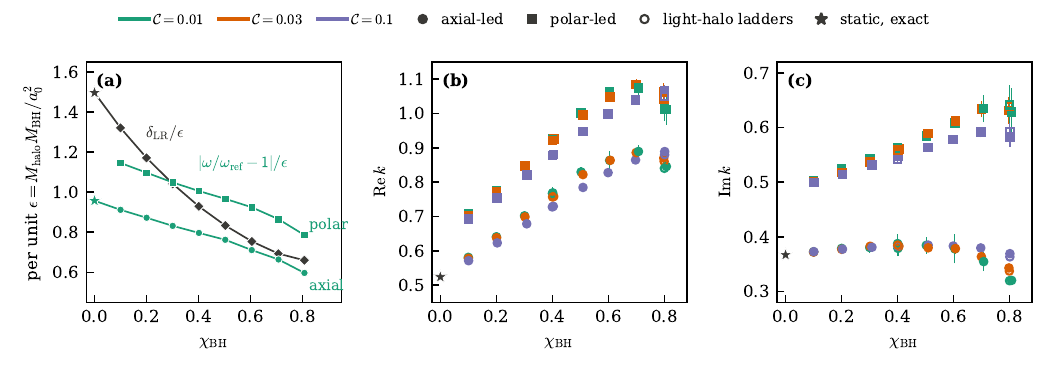}
\caption{The LR density and the coefficient $k$ of the $(2,2,0)$ mode against the spin of the BH. (a) The LR density $\dLR/\epsilon$, in black, and the magnitude of the remainder per unit $\epsilon$, in green, for the axial-led and polar-led modes along the spin sweep at $\mathcal{C}=0.01$. (b) and (c) The real and imaginary parts of $k=(\omega/\wref-1)/\dLR$ for $\mathcal{C}=0.01$, $0.03$ and $0.1$, with circles for axial-led and squares for polar-led modes. Open symbols are the light-halo ladders, and the stars are the exact static axial-led values. The error bars are the numerical errors of the remainder. Lighter halos, whose remainders carry larger relative errors, and the spin $\chi_{\rm BH}=0.9$, where the remainder is not resolved, are not shown.}
\label{fig:klr}
\end{figure*}

The reference mode of the Letter is the Kerr mode of the local BH, redshifted, $\wref=(e^\Phi/\mu)\,\omega_{\rm Kerr}(\chiloc)$, which equals $[\kappa/\kappa_{\rm Kerr}(1,\chiloc)]\,\omega_{\rm Kerr}(\chiloc)$ with $\omega_{\rm Kerr}$ in units of the Kerr mass.
Rather than using Kerr frequencies computed with Leaver's method, we compute them using the same numerical solver as for the halo modes, in the same parity sector and at the same spectral resolution. We call the fractional difference $\omega/\wref-1$ the remainder. On every halo of the spin sweep and of the light-halo ladders with $\chi_{\rm BH}\leq0.8$, the reference mode agrees with Leaver's frequency at $\chiloc$, scaled by the same factor $\kappa/\kappa_{\rm Kerr}(1,\chiloc)$, to better than $6\times10^{-9}$. Between the two finest $N_z$, it changes by about a thousandth of the change of the halo mode, so the remainder changes with resolution by the same amount as the halo mode. The numerical error of the remainder is therefore that of the halo mode alone, which the error budget below estimates directly. Computing the reference with the same solver keeps the conventions and the discretisation of the two calculations identical, but it does not reduce this error.

\section*{The halo's density at the LR}
For a rotating BH we define the LR density as
\begin{equation}
\dLR=4\pi R_c^2\,\varepsilon,
\end{equation}
evaluated at the co-rotating circular photon orbit in the equatorial plane.
Here $R_c=\sqrt{g_{\phi\phi}}$ is the circumferential radius of the orbit and $\varepsilon$ is the prescribed profile of Eq.~\eqref{eq:profile}.
In the signature $(-,+,+,+)$, the radial coordinate of the co-rotating LR is determined by
\begin{equation}
\partial_r g_{tt}
+2\Omega\,\partial_r g_{t\phi}
+\Omega^2\partial_r g_{\phi\phi}=0,
\end{equation}
where the derivative is taken at fixed $\Omega$, and
\begin{equation}
\Omega=\frac{-g_{t\phi}+\sqrt{g_{t\phi}^2-g_{tt}g_{\phi\phi}}}{g_{\phi\phi}}
\end{equation}
is the angular velocity of a co-rotating photon on a circular orbit.
For a static cluster, the LR sits at $\rho=3m(\rho)$, with $\rho$ the areal radius and $m$ the Misner--Sharp mass, and $\dLR=dm/d\rho=4\pi\rho^2\varepsilon$ there.
In this case, $\dLR$ equals the local density divided by the mean enclosed density within the LR, and determines the Lyapunov exponent of the LR in units of its orbital frequency, $\lambda/\Omega_{\rm LR}=(1-3\dLR)^{1/2}$~\cite{Fonseca_2026}.

For the static profile of Ref.~\cite{Fernandes_2025} we compute $\dLR$ from the closed-form metric, using $\rho=b^2\tilde r$ and $1-2m/\rho=(1+2\tilde r b'/b)^2$. At $a_0\approx100\,\MBH$ this gives $\dLR=1.497\,\epsilon$, where $\epsilon=\Mh\MBH/a_0^2$. The value agrees with the semi-analytic static law $\dLR=[(3+\sqrt3)/3]\,(1-5.1\,\MBH/a_0)\,\epsilon$ of our eikonal analysis. On the rotating halo,s $\dLR$ is again linear in $\epsilon$, but its coefficient falls with spin, because the co-rotating LR moves inward to where the profile of Eq.~\eqref{eq:profile} is suppressed. Along the spin sweep it drops to less than half of its static value by $\chi_{\rm BH}=0.8$, as Fig.~\ref{fig:klr}(a) shows.

Figure~\ref{fig:klr}(b) and (c) show the coefficient $k=(\omega/\wref-1)/\dLR$ of the $(2,2,0)$ mode. On the closed-form static metric, described with the benchmarks below, the axial-led mode gives $k=0.524+0.367i$ at the two halo masses $\Mh\approx0.5$ and $1\,\MBH$, converged in $N_z$ and $w_E$ to $10^{-3}$. The static polar-led runs did not converge in $N_z$ on this metric, and we do not use them. On the rotating halos, $k$ rises smoothly with spin. In the axial-led sector, its real part grows by about $70\%$ between the static limit and $\chi_{\rm BH}=0.7$, while its imaginary part stays near $0.38$ up to $\chi_{\rm BH}=0.6$. The polar-led $k$ is larger by about $20\%$ in its real part and by $35\%$ or more in its imaginary part, and the difference in the imaginary part grows with spin. The coefficient depends only weakly on the compactness. Between $\mathcal{C}=0.01$ and $0.1$ it changes by at most $7\%$ for $\chi_{\rm BH}\leq0.7$, and only the axial-led imaginary part at $\chi_{\rm BH}=0.8$ differs by more, by up to $15\%$. The light-halo ladders, which have smaller halo scales of $a_0\approx60$--$95\,\MBH$, give the same $k$ as the spin sweep to within $2\%$ at equal compactness.

The rise of $k$ only partly compensates the fall of $\dLR$. The remainder per unit $\epsilon$ therefore still decreases with spin, but less steeply than $\dLR$, as Fig.~\ref{fig:klr}(a) shows. In the axial-led sector it falls by a factor of $1.6$ between the static limit and $\chi_{\rm BH}=0.8$, while $\dLR$ falls by a factor of $2.3$.

\section*{Metric and fluid perturbations}

\subsection*{Ansatz and spectral expansion}

We extend the METRICS formalism~\cite{Chung_2023, Chung_2024, Chung_2024b}
to include the Lagrangian displacement of the fluid alongside the metric perturbations.
We parametrise the metric perturbations $h_{\mu\nu}$ and the fluid displacement
$\xi^\mu$ using nine unknown scalar functions $h_k(r,\chi)$, with the ansatz
\begin{equation}\label{eq:pert_ansatz}
X_A(t,r,\chi,\phi)
=
\mathcal{P}_0(r)e^{im\phi-i\omega t}
\sum_{k=1}^{9}\tau_{Ak}[h_k(r,\chi)],
\end{equation}
where $X_A$ collectively denotes the components of $h_{\mu\nu}$ and $\xi^\mu$,
and $\tau_{Ak}$ are prescribed template operators.
Six functions describe the metric perturbations in the Regge--Wheeler-type
gauge of METRICS, with $h_{\chi\phi}=0$, while the remaining three describe
the Lagrangian displacement of the fluid.
Table~\ref{tab:templates} lists the templates.
The angular differential operators appearing in the templates act on
the angular dependence of $h_k$.

\begin{table}[t]
\caption{Templates of the nine unknowns, with $q=(r-r_+)/r$. The first six are those of METRICS, and the last three describe the Lagrangian displacement $\xi^\mu$ of the fluid. The function $h_8$ is the polar part of the tangential displacement and $h_9$ its axial part.}
\label{tab:templates}
\begin{ruledtabular}
\begin{tabular}{lll}
unknown & component & template \\
\hline
$h_1$ & $h_{tt}$ & $r^2$ \\
$h_2$ & $h_{tr}$ & $r^2q^{-1}$ \\
$h_3$ & $h_{rr}$ & $r^2q^{-2}$ \\
$h_4$ & $h_{\chi\chi}$, $h_{\phi\phi}$ & $r^3/(1-\chi^2)$, $r^3(1-\chi^2)$ \\
$h_5$ & $h_{t\phi}$, $h_{t\chi}$ & $-r^2(1-\chi^2)\partial_\chi$, $im\,r^2/(1-\chi^2)$ \\
$h_6$ & $h_{r\phi}$, $h_{r\chi}$ & $-r^2q^{-1}(1-\chi^2)\partial_\chi$, $im\,r^2q^{-1}/(1-\chi^2)$ \\
$h_7$ & $\xi^r$ & $r$ \\
$h_8$ & $\xi^\chi$, $\xi^\phi$ & $(1-\chi^2)\partial_\chi$, $im/(1-\chi^2)$ \\
$h_9$ & $\xi^\chi$, $\xi^\phi$ & $im$, $-\partial_\chi$ \\
\end{tabular}
\end{ruledtabular}
\end{table}

In Eq.~\eqref{eq:pert_ansatz}, the asymptotic factor $\mathcal{P}_0$ is given by
\begin{equation}\label{eq:P0}
\mathcal{P}_0(r)
=e^{i\omega r_*}
\left(\frac{r-r_+}{r}\right)^{
-i(2\omega-m\Omega_H)r_+/b},
\end{equation}
where $b=2\kappa r_+$ and $r_*$ is the tortoise coordinate defined along the rotation axis by
\begin{equation}
\frac{\dd r_*}{\dd r}
=
\left(-\frac{g_{rr}}{N^2}\right)^{1/2}
\Bigg|_{\chi\to1},
\qquad
N^2=g_{tt}-\frac{g_{t\phi}^2}{g_{\phi\phi}},
\end{equation}
in the metric signature $(+,-,-,-)$.
For Kerr, this definition gives $dr_*/dr=(r^2+a^2)/\Delta$ in Boyer--Lindquist coordinates.
For the regular, nonextremal horizons considered here, $dr_*/dr\sim[2\kappa(r-r_+)]^{-1}$ near the horizon, so
$\mathcal{P}_0(r)\sim (r-r_+)^{-i(\omega-m\Omega_H)/(2\kappa)}$,
corresponding to the ingoing boundary condition. 
At spatial infinity,
$dr_*/dr=1+2M/r+O(r^{-2})$,
so $\mathcal{P}_0(r)\sim e^{i\omega r}r^{2iM\omega}$, corresponding to the outgoing boundary condition.
The original METRICS asymptotic factor uses $e^{i\omega r}r^{2iM\omega}$ for the outgoing part, together with a separate horizon factor.
Although both prescriptions impose the same asymptotic boundary conditions, the original choice leaves additional radial phase variation across the halo
in the smooth part of the perturbation functions.
Using the tortoise coordinate obtained from the numerical background absorbs this variation and improves the convergence of their spectral expansions.

Each unknown function is expanded as
\begin{equation}
h_k(r,\chi)
=
\sum_{n=0}^{N_z}
\sum_{\ell}
v_{kn\ell}\,
T_n(z)\,
\bar P_\ell^{|m|}(\chi),
\end{equation}
where $v_{kn\ell}$ are complex constant , $T_n(z)$ denotes the $n$-th Chebyshev polynomial, and $z$ is the compactified radial coordinate is defined by
\begin{equation}
z=\frac{2r_+}{r}-1,
\end{equation}
which maps the horizon and spatial infinity to $z=1$ and $z=-1$, respectively. 
$\bar P_\ell^{|m|}(\chi)$ denotes the normalized associated Legendre function, which satisfy
\begin{equation}
\int_{-1}^{+1} \dd \chi \bar P_\ell^{|m|}(\chi) \bar P_{\ell'}^{|m|}(\chi) = \delta_{\ell \ell'}. 
\end{equation}
We solve the perturbation equations separately in two sectors distinguished by their parity under equatorial reflection, $\chi\to-\chi$.
Since
\begin{equation}
\bar P_\ell^{|m|}(-\chi) = (-1)^{\ell+|m|} \bar P_\ell^{|m|}(\chi),
\end{equation}
The angular basis functions have even or odd parity depending on $\ell+|m|$.
In the polar-led sector, $h_1$ to $h_4$, $h_7$, and $h_8$ are expanded using harmonics with $\ell+|m|$ even, while $h_5$, $h_6$, and $h_9$
use harmonics with $\ell+|m|$ odd.
In the axial-led sector, these parity assignments are reversed.
We retain $N_\chi+1$ angular harmonics for each unknown function.
Because the background spacetime is symmetric under equatorial reflection, the two sectors decouple.


\subsection*{The matter response}

We model the perturbed halo as an anisotropic fluid described by a Lagrangian displacement $\xi^\mu$. The background Einstein cluster is exactly such a fluid with vanishing radial pressure, but its perturbations need not be. A cluster of collisionless particles responds to a perturbation through its distribution function, which in general develops radial pressure and shear stresses. The fluid description below, with its closure for the tangential pressures, is therefore a phenomenological model of the matter response and does not follow uniquely from the Einstein-cluster model.

In the metric signature $(-,+,+,+)$, the Lagrangian perturbation of the metric is
\begin{equation}
\Delta g_{\mu\nu} =h_{\mu\nu}+\mathcal{L}_\xi g_{\mu\nu}.
\end{equation}
For a comoving Lagrangian perturbation, the normalization of the four-velocity gives
\begin{equation}
\Delta u^\mu =\frac12 u^\mu u^\alpha u^\beta \Delta g_{\alpha\beta}.
\end{equation}
We assume that the stress tensor of the fluid stays diagonal in its comoving frame and that the fluid exchanges no heat. The energy component of the conservation law, $u_\nu\nabla_\mu T^{\mu\nu}=0$, then integrates to the first law of an anisotropic medium,
\begin{equation}
\Delta\varepsilon =-\frac12\sum_i(\varepsilon+p_i) e_i^\alpha e_i^\beta\Delta g_{\alpha\beta},
\end{equation}
where the sum runs over the three spatial directions of the comoving orthonormal frame, with unit vectors $e_i^\mu$ and corresponding pressures $p_i$.
We impose $\Delta p_r=0$, which keeps the radial pressure of the background zero, although a kinetic description would in general let it develop.
For the tangential pressures, we adopt the closure
\begin{equation}\label{eq:closure}
\Delta p_i=c_i^2\Delta\varepsilon, \qquad i=\theta,\phi.
\end{equation}
We take $c_i^2=p_i/\varepsilon$ as the baseline prescription, which keeps the ratio of pressure to energy density of each fluid element fixed.
For the undepleted profiles, this ratio can exceed unity near the horizon.
In the production calculations, we impose an upper bound $c_i^2\leq1/3$ and compare the resulting frequencies with those obtained using the uncapped prescription to assess the sensitivity to this modelling choice. The closure is the main modelling uncertainty of the calculation. On static halos, the axial-led sector does not depend on it, and for the polar-led modes we quote the difference between the capped and uncapped closures, $11$--$38\%$ of the remainder, as a model uncertainty. A kinetic treatment of the cluster would replace the fluid closure altogether. The perturbations of the frame vectors are constructed from the perturbed metric and four-velocity.
Their Lagrangian and Eulerian variations satisfy
\begin{equation}
\Delta k^\mu
=\delta k^\mu+\mathcal{L}_\xi k^\mu,
\end{equation}
and similarly for $s^\mu$.
The Eulerian perturbation of the stress-energy tensor entering the Einstein equations is
\begin{equation}
\delta T^\mu{}_\nu
=\Delta T^\mu{}_\nu
-\mathcal{L}_\xi T^\mu{}_\nu.
\end{equation}

The fluid displacement enters the linearized Einstein equations through the perturbation of the stress-energy tensor.
In regions of low matter density, the coupling between the fluid displacement and the metric perturbations becomes weak.
Consequently, the fluid displacement can be poorly constrained by the Einstein equations alone, leading to spurious approximate roots in the discretized eigenvalue problem.
To improve the numerical accuracy, we supplement the ten linearized Einstein equations with the four perturbed matter conservation equations,
\begin{equation}
\begin{split}
\delta(\nabla_\mu T^\mu{}_\nu)
={}&\partial_\mu\Delta T^\mu{}_\nu
+\Gamma^\mu{}_{\mu\lambda}\Delta T^\lambda{}_\nu
-\Gamma^\lambda{}_{\mu\nu}\Delta T^\mu{}_\lambda\\
&+\Delta\Gamma^\mu{}_{\mu\lambda}T^\lambda{}_\nu
-\Delta\Gamma^\lambda{}_{\mu\nu}T^\mu{}_\lambda
=0,
\end{split}
\end{equation}
where $\Delta\Gamma^\alpha{}_{\mu\nu}$ is computed from
$\Delta g_{\mu\nu}$.
The Eulerian and Lagrangian variations of the conservation law agree because the background stress-energy tensor is conserved.
By the contracted Bianchi identities, these four equations follow from the linearized Einstein equations in the continuum.
At finite spectral resolution, however, they provide additional conditions that help constrain the fluid displacement and improve numerical convergence.
In Lagrangian form, they require only first derivatives of the background energy density and pressures, and metric derivatives up to third order.
For static backgrounds, the axial-led perturbation equations are independent of the pressure closure $c_i^2$ and reduce to the master equation of Refs.~\cite{Cardoso_2022, Pezzella_2025}.
For the static depleted-halo benchmark considered, the two-dimensional calculations agree with independent one-dimensional axial and polar solutions to absolute differences of approximately $2$--$5\times10^{-6}$ in the complex fractional frequency remainder.

\section*{Eigenvalue problem}
\subsection*{Discretization of the differential operator}
We construct the linearized perturbation operator numerically at each collocation point, without generating the coefficient functions symbolically.
At each point $(r,\chi)$, the background spacetime is specified by the values of the metric components and their partial
derivatives.
We refer to this collection of quantities as the \emph{background jets}.
The construction requires derivatives of the background metric up to second order for the linearized Einstein equations, and up to third order for the fluid source terms.

The perturbation equations are linear in the unknown functions $h_k(r,\chi)$ and their derivatives, which we collectively
refer to as the \emph{perturbation jets}.
At each collocation point, we use the background jets to evaluate the coefficients multiplied to the perturbation jets.
The required perturbation derivatives extend up to second order in the radial coordinate and fourth order in the
angular coordinate, with the higher angular derivatives evaluated using the associated Legendre equation.
The frequency dependence enters through the time derivatives of the perturbations and the radial derivatives of the
asymptotic factor $\mathcal{P}_0$.
Consequently, the coefficients are polynomials in $\omega$.

We evaluate the ten linearized Einstein equations in trace-reversed form,
\begin{equation}
E^j{}_a = \delta R^j{}_a - 8\pi\,\delta\left( T^j{}_a-\frac12\delta^j{}_a T \right),
\end{equation}
for the ten index pairs $j\leq a$, together with the four perturbed matter conservation equations.
The coefficients evaluated at each collocation point are then combined with the Chebyshev and associated Legendre basis functions and their derivatives to assemble the spectral operator,
\begin{equation}
\mathbf{D}(\omega) = \sum_{p=0}^{3}\omega^p\mathbf{D}_p.
\end{equation}
The resulting matrix has $14(N_z+1)(N_\chi+1)$ rows and $9(N_z+1)(N_\chi+1)$ columns, corresponding to fourteen equations and nine unknown functions at each collocation point.

This numerical construction avoids the large symbolic expressions and associated cancellations encountered in the original METRICS implementation.
We perform the operator construction in double precision. 
For the tested Kerr backgrounds, the resulting QNM frequencies agree with Leaver's method to approximately $2\times10^{-12}$.
The operator assembly takes a few seconds.

After assembling the spectral operator, we normalize the Einstein and matter conservation equations separately.
Each row corresponding to the ten linearized Einstein equations is normalized by its largest coefficient modulus.
In contrast, all four matter conservation equations at all collocation points are normalized by a single factor, defined as the inverse of the largest coefficient modulus.
This prevents the conservation equations from being artificially amplified in regions of low matter density, where their coefficients become small.
We further multiply the conservation equations by a relative weight $w_E$, as discussed below.

\subsection*{Eigenvalue problem and boundary conditions.}
The collocated system $\mathbf{D}(\omega)\mathbf{v}=0$ has more equations than unknowns, and we solve it as in Ref.~\cite{Chung_2024}.
To fix the overall normalization of the eigenvector, we set the $n=0$ Chebyshev coefficient of the leading function in the $\ell=|m|$ harmonic to unity, with $h_1$ leading the polar-led modes and $h_5$ the axial-led modes.
The remaining coefficients and $\omega$ are determined using Gauss--Newton iteration, with each update obtained from a linear least-squares problem.

At finite resolution, the least-squares residual saturates at the truncation error and is therefore not used as the stopping criterion.
Instead, we terminate the iteration when the relative frequency update falls below a prescribed tolerance.
We use $10^{-11}$ for the halo modes and $10^{-12}$ for the Kerr reference modes.
For the overtone $(2,2,1)$, we relax the tolerance to $10^{-9}$, as a tighter tolerance did not change the resulting frequency within the maximum of 40 iterations.

The iteration is initialized using the reference frequency $\wref$.
We solve the eigenvalue problem for successive values of $w_E$, using the frequency and eigenvector obtained at the preceding weight as initial guesses.
No explicit boundary-condition rows are imposed. 
Instead, the asymptotic factor $\mathcal{P}_0$ incorporates the prescribed ingoing and outgoing behaviours at the horizon and spatial infinity, respectively, while the remaining functions are represented by Chebyshev expansions on the compactified radial domain $z\in[-1,1]$.
The powers of $q=(r-r_+)/r$ in the templates account for the prescribed near-horizon behaviour of the individual perturbation components in the chosen coordinates.

\subsection*{Weighting the conservation equations}
We define the residual of the linearized Einstein equations as
\begin{equation}
E^\mu{}_\nu=\delta G^\mu{}_\nu-8\pi\,\delta T^\mu{}_\nu. 
\end{equation}
For a background satisfying the Einstein equation, $G^\mu{}_\nu=8\pi T^\mu{}_\nu$, the linearized contracted Bianchi identity gives
\begin{equation}
\bar\nabla_\mu E^\mu{}_\nu = -8\pi\,\delta\!\left(\nabla_\mu T^\mu{}_\nu\right),
\label{eq:bianchi-residual}
\end{equation}
where $\bar\nabla$ denotes the covariant derivative associated with the background metric.
Therefore, any exact solution of the linearized Einstein equations also satisfies the perturbed matter conservation equations, independently of the numerical weight $w_E$.
At finite spectral resolution, however, the computed frequency may depend on $w_E$, providing a diagnostic of numerical sensitivity. 
Furthermore, Eq.~\eqref{eq:bianchi-residual} relates the conservation residual to the covariant derivative of the Einstein residual, so the two residuals need not decrease at the same rate as the spectral resolution is increased.

We measure the residuals of the two blocks of equations separately. For a converged mode we evaluate $\mathbf{D}(\omega)\mathbf{v}$ with the rows normalized as described above but without the weight $w_E$, and with the eigenvector normalized so that its leading coefficient is unity. The Einstein residual is the Euclidean norm of the ten field-equation rows over all collocation points, and the conservation residual is the corresponding norm of the four conservation rows. Because the conservation rows share one normalization factor, set by their largest coefficient and hence by the density of the halo, the conservation residual measures the error per unit matter. It lies between $10^{-6}$ and $10^{-5}$ for every halo from $\Mh=6\times10^{-4}$ to $10\,\MBH$.

On the closed-form static metric used in the benchmarks below, the axial-led conservation residual reaches $10^{-14}$ at $N_z=48$. On the numerical rotating backgrounds it is $2$--$8\times10^{-6}$ and is largest between $r_+$ and $1.4\,r_+$. It changes little between backgrounds with $N_x=200$, $260$ and $300$. It decreases slowly with $N_z$, roughly as $1/N_z$, for $\Mh=1.03\,\MBH$ at $\chi_{\rm BH}=0.8$ and $w_E=0.01$ from $5.4\times10^{-6}$ at $N_z=40$ to $3.7\times10^{-6}$ at $N_z=56$. Lowering $w_E$ does not reduce it.

The weight instead changes how the least-squares solve distributes this residual. For the lightest halo, with $\Mh=6\times10^{-4}\,\MBH$ at $\chi_{\rm BH}=0.8$ and $N_z=40$, the conservation residual stays at $5.5\times10^{-6}$ for every $w_E$, while the Einstein residual falls from $3.1\times10^{-7}$ at $w_E=1$ to $1.2\times10^{-8}$ at $w_E=0.1$ and $3.5\times10^{-9}$ at $w_E=0.01$. The axial-led remainder is $7\times10^{-8}$ at $w_E=0.01$. Its offset from that value falls by a factor of $120$ between $w_E=1$ and $0.1$ and by a factor of $17$ between $0.1$ and $0.03$, close to the factors $100$ and $12$ expected for an offset proportional to $w_E^2$. The two light-halo ladders test the weight directly, because linear response requires the remainder to be proportional to the halo mass. At $w_E=1$ the remainder per unit halo mass grows by a factor of up to $550$ between $\Mh\approx8$ and $6\times10^{-4}\,\MBH$, as an error independent of the halo mass would. At $w_E=0.01$ it is constant to within $10\%$ from $\Mh\approx0.006$ to $0.6\,\MBH$ and changes smoothly with the compactness above that. Below $\Mh\approx0.006\,\MBH$ the remainder falls to $10^{-7}$ and its absolute numerical error of a few times $10^{-8}$ dominates. For the heaviest halo of each light-halo ladder, with $\Mh\approx8$--$10\,\MBH$, the remainder changes by at most $0.8\%$ between $w_E=0.1$ and $0.003$. A smaller weight also improves the convergence in $N_z$. For $\Mh=1.03\,\MBH$ at $\chi_{\rm BH}=0.8$ the axial-led remainder changes by $0.7\%$ between $N_z=40$ and $56$ at $w_E=0.01$, and by $3\%$ at $w_E=0.1$.

These observations fix the choice of the weight. It must be small enough that the offset proportional to $w_E^2$ is negligible. For the lightest halo, the offset at $w_E=0.03$ is still $40\%$ of the remainder, and the $w_E^2$ scaling places it near $5\%$ at $w_E=0.01$. It must also stay well above the coupling of the matter to the field equations, which is of order $\dLR$, or the displacement is no longer determined by its own equations. On the closed-form static halo with $\Mh\approx10\,\MBH$, where $\dLR\approx1.5\times10^{-3}$, the error grows from $5\times10^{-8}$ at $w_E=1$ to $8\times10^{-8}$ at $w_E=0.01$, the first sign of this limit. We therefore use $w_E=0.01$ and quote the difference between $w_E=0.03$ and $0.01$ as an error. Since the offset scales as $w_E^2$, the part remaining at $w_E=0.01$ is about an eighth of this difference, so the quoted error is conservative. For the heaviest halo of every ladder, with $\Mh\geq5\,\MBH$, we also solve at $w_E=0.003$. With the rows weighted, the polar-led mode also converges in resolution, even with the uncapped closure. For the halo with $\Mh=9.5\,\MBH$ at $\chi_{\rm BH}=0.4$ and $c_i^2=p_i/\varepsilon$, the change from $N_z=32$ to $40$ falls from $5\times10^{-5}$ at $w_E=0.1$ to $7\times10^{-6}$ at $w_E=0.01$.

We have not identified the origin of the conservation residual on rotating halos, and the results above do not depend on it. Because the static test uses the exact metric and the rotating cases use numerical metrics, the comparison alone cannot separate the effect of rotation from that of the background, although the independence of $N_x$ argues against a background origin. The slight, algebraic decrease with $N_z$ is what a spectral expansion gives when the function it represents is not smooth, which suggests structure in the displacement near the horizon of a rotating halo, but we have not shown this directly. In either case, the weight controls only how the residual feeds into the frequency, and the benchmarks below show that at $w_E=0.01$ it no longer does so within the quoted errors.

Solutions of the full system that need no weight confirm the weighted modes. The first is the axial master equation of the static halo, in which the fluid is eliminated analytically~\cite{Cardoso_2022, Pezzella_2025}, solved on a complex contour. For $\Mh\approx\MBH$ and $a_0\approx100\,\MBH$ it gives the remainder $7.7653\times10^{-5}+5.4470\times10^{-5}i$. METRICS reproduces it to $1.5\times10^{-8}$, or $0.016\%$, at $N_z=48$, with the same value for every $w_E$ from $1$ to $10^{-3}$ and with the field equations alone. The difference falls from $4.6\times10^{-7}$ at $N_z=32$ to $7.2\times10^{-8}$ at $40$ and $1.5\times10^{-8}$ at $48$. For the heavy halo with $\Mh\approx10\,\MBH$, where $\mathcal{C}\approx0.1$, the exact remainder is $7.4618\times10^{-4}+5.2548\times10^{-4}i$ and METRICS reproduces it at $N_z=40$ to $5\times10^{-8}$ at $w_E=1$, $8\times10^{-8}$ at $w_E=0.01$ and $1.0\times10^{-7}$ with the field equations alone, at most $0.011\%$. A smaller weight is slightly worse here, as expected once $w_E$ approaches the coupling of the matter. The second is the exact first-order term in the spin, from the same equation at $O(J)$. We subtract $\mathrm{rem}_0+\mathrm{rem}'(0)\,\chi_{\rm BH}$, evaluated on each background, from the axial-led METRICS modes at $\chi_{\rm BH}=0.1$ and $0.2$ for $\Mh\approx\MBH$ and $3\,\MBH$. At $w_E=0.01$, the imaginary part of the difference grows by $4.4$ between the two spins, as a term quadratic in the spin must, and its real part stays below $0.2\%$ of the remainder. At $w_E=0.1$ the same ratio is $13$ for one halo and $-4$ for the other, so that solution still carries the least-squares compromise. The weighted modes are therefore the modes of the full system, to within the quoted errors.

\section*{Error assessment}

\subsection*{Resolution and error budget}Table~\ref{tab:production} lists the production parameters. Table~\ref{tab:errorbudget} lists the errors of the remainder $\omega/\wref-1$. For $\chi_{\rm BH}\leq0.8$ the numerical errors are at most about $4\%$ of the remainder for $\Mh\gtrsim0.5\,\MBH$, with a median of $0.4\%$. For lighter halos, the remainder falls linearly with the halo mass and the absolute errors stay roughly constant, so the relative error grows. Down to $\Mh\approx10^{-3}\,\MBH$ the remainder still lies on the linear trend, as the light-halo panel of the Letter shows.

\begin{table}[t]
\caption{Production parameters of the mode calculations on the halo backgrounds.}
\label{tab:production}
\begin{ruledtabular}
\begin{tabular}{ll}
quantity & value \\
\hline
backgrounds & $N_x=200$ or $260$, $N_y=6$ \\
radial resolution & $N_z=48$ and $40$ on the light-halo ladders, \\
 & $N_z=40$ with $48$ as a check on the spin sweep \\
 & and $N_z=40$, $48$, $56$ at $N_x=260$ \\
angular resolution & $N_\chi=8$, $10$ and $12$ for $\chi_{\rm BH}\leq0.55$, \\
 & $\leq0.85$ and above \\
closure & $c_i^2=p_i/\varepsilon$ capped at $1/3$ \\
conservation weight & $w_E=0.01$, with $0.03$ and $0.003$ as checks \\
fluid mask & $\eta=10^{-6}$ of the peak density \\
asymptotic factor & tortoise coordinate along the axis \\
\end{tabular}
\end{ruledtabular}
\end{table}

\begin{table}[t]
\caption{Error budget of the remainder $\omega/\wref-1$ of the $(2,2,0)$ mode for $\chi_{\rm BH}\leq0.8$. The numerical errors are absolute. The closure uncertainty, which affects only polar-led modes, is relative to the remainder. The two background rows are measured at $\chi_{\rm BH}=0.7$ and $0.8$, as described in the text.}
\label{tab:errorbudget}
\begin{ruledtabular}
\begin{tabular}{lll}
source & axial-led & polar-led \\
\hline
$N_z=40\to48$ or $56$ & $\leq2\times10^{-6}$ & $\leq1.1\times10^{-5}$ \\
$w_E=0.03\to0.01$ & $\leq2.2\times10^{-6}$ & $\leq1.0\times10^{-5}$ \\
background, $N_x=200\to260$ & $\leq6\times10^{-7}$ & $\leq4.4\times10^{-6}$ \\
background, $N_x=260\to300$ & $\leq4.2\times10^{-8}$ & $\leq1.2\times10^{-7}$ \\
background, $N_y=6$ & $\sim10^{-8}$ & $\sim10^{-8}$ \\
closure, capped against uncapped & none & $11$--$38\%$ \\
\end{tabular}
\end{ruledtabular}
\end{table}

The resolution of the mode solver is tested directly. Every halo of the two light-halo ladders is computed at both $N_z=40$ and $48$, and we quote $N_z=48$. On the spin sweep we use $N_z=40$ and repeat at $N_z=48$ the halos with $\Mh\approx0.1$ and $3\,\MBH$ at $\chi_{\rm BH}=0.1$ and $0.9$ and the halo with $\Mh\approx3\,\MBH$ at $\chi_{\rm BH}=0.5$. The eight halos at $N_x=260$ are computed at $N_z=40$, $48$ and $56$, and we quote $N_z=56$. At $\chi_{\rm BH}=0.1$ and $0.5$ this moves the remainder by at most $7\times10^{-7}$. At $\chi_{\rm BH}\approx0.9$ it moves the remainder by up to $5\times10^{-5}$ in the axial-led and $9\times10^{-4}$ in the polar-led sector, which is why the remainder is not resolved there. The resolution of the backgrounds is tested by refinement. At $\chi_{\rm BH}=0.7$, where $a_0/r_H$ is larger than for every halo with $\chi_{\rm BH}\leq0.8$ kept at $N_x=200$, refining from $N_x=200$ to $260$ moves the remainder of the heavier halos by at most $6\times10^{-7}$ in the axial-led and $4.4\times10^{-6}$, or $0.6\%$, in the polar-led sector. On the two halos with $\Mh\approx0.1\,\MBH$ the same refinement moves the remainder by at most $0.5\%$ at $\chi_{\rm BH}=0.7$ and $2\%$ at $\chi_{\rm BH}=0.8$. At $\chi_{\rm BH}=0.8$ refining from $N_x=260$ to $300$ moves it by at most $4.2\times10^{-8}$ in the axial-led and $1.2\times10^{-7}$ in the polar-led sector. A single polar-led run at $N_z=48$ on the halo with $\Mh\approx13\,\MBH$ lay $15\%$ off at $N_x=260$ and agrees with its neighbours at $N_x=300$. The angular resolution $N_y=6$ contributes about $10^{-8}$ for $\chi_{\rm BH}\leq0.8$.

The closure is the largest uncertainty of the polar-led modes. Replacing the capped sound speeds by the uncapped ratio $c_i^2=p_i/\varepsilon$ changes the polar-led remainder by $11$--$15\%$ at $\chi_{\rm BH}\leq0.4$ and by $25$--$38\%$ at $\chi_{\rm BH}=0.8$. The difference comes entirely from the superluminal layer next to the horizon. A physical cluster has no matter there, so for the halos of astrophysical interest this uncertainty is absent. The axial-led modes do not depend on the closure.

\section*{Consitency Checks}
\subsection*{Validation with Kerr quasinormal modes}With the numerical operator, the Kerr $(2,2,0)$ mode agrees with Leaver's method~\cite{Leaver_1986, Stein_2019} to $\lesssim 2\times10^{-12}$ for $\chi = 0$--$0.9$, with exponential convergence and equal frequencies in the two sectors (Fig.~\ref{fig:validation}a). On the halo of Refs.~\cite{Cardoso_2022, Pezzella_2025}, METRICS agrees with our one-dimensional solution of the axial master equation to $10^{-7}$--$10^{-9}$ at $a_0 = 100\,\MBH$. For $a_0 \gtrsim 10^3$, the asymptotic factor must use the exact tortoise coordinate. The shift per unit compactness tends to $-1$ in both its real and imaginary parts, with a correction of order $\MBH/a_0$ (cf. Fig.~\ref{fig:validation}b). This limit is exact, since a halo much larger than the BH only rescales the BH's time by the redshift $1 - \Mh/a_0$ (cf. Eq.~(21) of Ref.~\cite{Pezzella_2025}). The numerical fits of that reference, $0.98$ and $1.04$, differ from it by $2\%$ and $4\%$, and the coefficient $1.1$ of Ref.~\cite{Cardoso_2022} by $\sim 10\%$. In the frequency itself such a difference $\Delta c$ in the coefficient is $\Delta c\,\mathcal{C}$, below $4\times10^{-4}$ for $\mathcal{C} \leq 10^{-2}$. It is larger, however, than the halo's imprint beyond the redshift, which is $1$--$2\%$ of the shift at $a_0 = 100\,\MBH$ and $0.1\%$ at $10^3\,\MBH$. The remainder is therefore validated by the agreement between the two codes, not by the published fits.

\subsection*{Quasinormal modes of static halos}On the halo of Refs.~\cite{Cardoso_2022, Pezzella_2025}, a Hernquist profile with a factor $1-2\MBH/r$, we compare the two-dimensional solver with our own one-dimensional Chebyshev solution of the axial master equation. At $a_0=100\,\MBH$ the two agree to $10^{-7}$--$10^{-9}$ in the frequency, and the shift per unit compactness agrees to five digits. For $a_0\gtrsim10^3\,\MBH$ the asymptotic factor must use the exact tortoise coordinate, since the factor with the total mass leaves a phase $2(M-\MBH)\,\omega\ln r$ across the halo. With it, the two-dimensional solver is converged to below $10^{-9}$ for $a_0\geq10^4\,\MBH$. There it gives a shift per unit compactness of $-1.000$ to $4\times10^{-4}$, the pure redshift, while the one-dimensional code reaches its own accuracy limit.

\subsection*{The Slow-Rotation Limit}To test the solver on a rotating halo with an independent result, we give the halo of Refs.~\cite{Cardoso_2022, Pezzella_2025} the frame dragging of Hartle~\cite{Hartle_1967, Hartle_Thorne_1968} at first order in $J$,
\begin{equation}
ds^2=-e^{\nu}dt^2+e^{\lambda}dr^2+r^2\left[d\theta^2+\sin^2\theta\,(d\phi-\varpi\,dt)^2\right].
\end{equation}
The frame-dragging function obeys $(r^4\,j\,\varpi')'=0$ with $j=e^{-(\nu+\lambda)/2}$, without a source, because a halo that co-rotates with the ZAMOs carries no angular momentum. Hence $\varpi'=-6J/(r^4j)$ with $\varpi\to2J/r^3$ at infinity. At first order in $J$ the frame-dragging function $\varpi$ of Eq.~\eqref{eq:bgmetric} loses its dependence on $\theta$, and the $\varpi$ here is that limit written in the areal radius. We write the metric in lapse form so that the horizon is a Killing horizon at every order in $J$. At first order in $J$, the axial perturbation, with the fluid closure, obeys a master equation that reduces to that of Ref.~\cite{Pani_2013} in vacuum, and we solve it with an independent one-dimensional code. The two-dimensional solver obtains the spin slope from a symmetric difference in $J$. A plain difference with $dJ=10^{-6}$ is off by an amount proportional to $dJ^2$ that becomes visible at high $N_z$, so we combine $dJ=2\times10^{-6}$ and $10^{-6}$ by Richardson extrapolation. The two codes then agree to $3\times10^{-8}$--$2\times10^{-6}$, which is $10^2$--$10^5$ times below the effect of the halo on the slope beyond the redshift.
\begin{figure*}[t]
\includegraphics[width=0.985\textwidth]{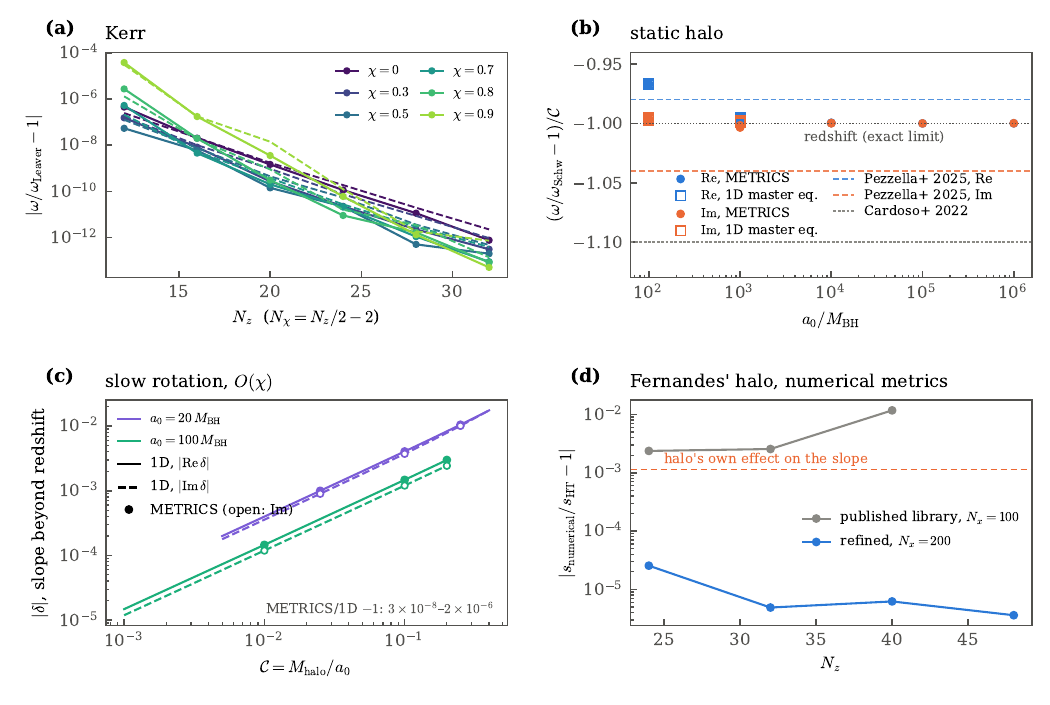}
\caption{Validation. (a) The Kerr $(2,2,0)$ mode against Leaver's method, axial-led (solid) and polar-led (dashed). (b) The shift of the axial $\ell = 2$ mode per unit compactness on the static halo of Refs.~\cite{Cardoso_2022, Pezzella_2025}, from METRICS and from our 1D solution, with the published coefficients and the exact large-$a_0$ limit, the redshift. The 1D solution is shown for $a_0 \leq 10^3\,\MBH$, beyond which its accuracy of $\sim 10^{-6}$ in $\omega$ is a percent-level error in the coefficient. (c) The slope beyond the redshift on the same halo at first order in the spin, from the 1D benchmark (lines) and METRICS (markers). (d) The numerical rotating metrics for the halo of Ref.~\cite{Fernandes_2025} against Hartle--Thorne on the independent static metric, as a function of $N_z$.}
\label{fig:validation}
\end{figure*}

We give the same halo Hartle's frame dragging~\cite{Hartle_1967, Hartle_Thorne_1968}, written in lapse form so that the horizon is a Killing horizon. The frame-dragging equation is source-free because the halo co-rotates with the ZAMOs. At first order in $J$, the axial perturbation, with the fluid closure, obeys a master equation that reduces to Ref.~\cite{Pani_2013} in vacuum, and we solve it with an independent one-dimensional code. METRICS obtains the spin slope from a symmetric difference in $J$, Richardson-extrapolated over $dJ = 2\times10^{-6}$ and $10^{-6}$. The two agree to $3\times10^{-8}$--$2\times10^{-6}$, $10^2$--$10^5$ times below the halo's effect on the slope beyond the redshift (Table~\ref{tab:ht}, Fig.~\ref{fig:validation}c).

For the numerical metric in Ref.~\cite{Fernandes_2025}, we build the static metric independently from the closed form in the Supplemental Material of Ref.~\cite{Fernandes_2025} and add Hartle--Thorne frame dragging. Symmetric slopes of the axial-led mode from the solver's rotating solutions at $\chi_{\rm BH} = 0.058$ and $0.116$, extrapolated to $\chi \to 0$, agree with this slope to $5\times10^{-6}$ (relative). The halo's own effect on the slope is $2.6\times10^{-4}$, so the fully numerical metrics resolve it, provided $N_x \geq 200$. At the library's $N_x = 100,$ they do not (Fig.~\ref{fig:validation}d).

\begin{table}[t]
\caption{Spin slope of the axial $(2,2)$ mode on the halo of Refs.~\cite{Cardoso_2022, Pezzella_2025} with Hartle--Thorne frame dragging. $\delta$ is the slope relative to the redshifted Kerr slope, minus one, from the 1D benchmark. $\Delta$ is the relative difference of METRICS from the benchmark at $(N_z, N_\chi) = (64, 6)$.}
\label{tab:ht}
\begin{ruledtabular}
\begin{tabular}{lll}
$\Mh/\MBH$, $a_0/\MBH$ & $10^3\,\delta$ & $10^8\,\Delta$ \\
\hline
2, 20 & $4.06 - 3.73i$ & $-9.1 - 1.5i$ \\
5, 20 & $10.5 - 10.1i$ & $-3.3 + 5.7i$ \\
1, 100 & $0.146 - 0.119i$ & $-22 + 18i$ \\
10, 100 & $1.47 - 1.20i$ & $7.0 + 0.8i$ \\
20, 100 & $2.99 - 2.44i$ & $160 - 110i$ \\
\end{tabular}
\end{ruledtabular}
\end{table}

\subsection*{Spinning black holes in Einstein-cluster halos.}The static limit of Fernandes' halo is not the halo of Refs.~\cite{Cardoso_2022, Pezzella_2025}, so the comparisons above validate the mode solver but not the numerical backgrounds. To test those, we construct the static solution of Fernandes' halo independently, from the closed-form conformal factor $b(\tilde r)$ of Ref.~\cite{Fernandes_2025}. The areal radius is $\rho=b^2\tilde r$, the mass function follows from $1-2m/\rho=(1+2\tilde r b'/b)^2$, and for an Einstein cluster with $p_r=0$ the potential obeys $\psi'=m'/(\rho-2m)$, so that $g_{tt}=-e^{2\psi}(1+2\tilde r b'/b)^2$ with $\psi(\infty)=0$. No input from the numerical solver enters. The static numerical solution matches this metric to $10^{-9}$ at $N_x=150$, and its axial mode to $10^{-7}$. We then add Hartle--Thorne frame dragging to the independent static metric and compare the spin slope with symmetric slopes of the numerical rotating solutions at $\chi_{\rm BH}=0.058$ and $0.116$, extrapolated to $\chi_{\rm BH}\to0$. For $\Mh\approx10\,\MBH$ and $a_0\approx100\,\MBH$ the two agree to $5\times10^{-6}$ from $N_z=32$ on, provided the backgrounds are refined to $N_x=200$. The halo's own effect on the slope beyond the redshift is $2.6\times10^{-4}$, fifty times larger, so the fully numerical metrics resolve the rotational imprint of the halo. At $N_x=100$ of the published solutions, they do not.

\section*{Higher Overtones}
\subsection*{Fitting Formulae}
The Letter fits the $(2,2,0)$ frequency by
\begin{equation}
\MBH\,\omega_{220}=\Lambda_M\,\omega_{\rm Kerr}(\Lambda_\chi\chi_{\rm BH})\,\bigl[1+\epsilon\,G(t,\mathcal{C})\bigr],
\label{eq:fitSM}
\end{equation}
with $t=1-\sqrt{1-\chi_{\rm BH}}$, $\mathcal{C}=\Mh/a_0$ and $\epsilon=\Mh\MBH/a_0^2$. A single polynomial in $t$ and $\mathcal{C}$ for the total shift $\Delta_{220}$ would need an accuracy of $10^{-4}$ to carry the remainder, which is about $1\%$ of the total at $\mathcal{C}=0.1$. We therefore keep the redshift and the spin renormalisation as factors that act on the Kerr frequency, and we fit them separately from the remainder, which is the part a ringdown can see.

The factors $\Lambda_M=\MBH/M_{\rm fit}$, with $M_{\rm fit}=\mu e^{-\Phi}$ the mass of the Kerr fit, and $\Lambda_\chi=\chiloc/\chi_{\rm BH}$ follow from $\kappa$, $\Omega_H$ and $J$ of each background, so they need no mode solver. Their form comes from the data. As $\mathcal{C}\to0$ at $a_0\approx100\,\MBH$, the quantity $\ln\Lambda_M+2\mathcal{C}$ tends to $x\,\epsilon$ with $x=8.8-49.8\,t^2$, to within $0.5$ between $\chi_{\rm BH}=0.1$ and $0.9$. The next term is $y\,\mathcal{C}^2$ with $y=0.26+2.0\,t^2$. At fixed spin, $x$ runs with $\ln a_0$, as the cross term $\Mh\MBH/a_0^2$ in the integral for the lapse suggests, since that integral is logarithmic between $\MBH$ and $a_0$. The difference $\ln\Lambda_\chi-\ln\Lambda_M$ is itself of order $\epsilon$. Adding terms to these leading ones until the largest error falls below $2\times10^{-4}$ gives
\begin{align}
\ln\Lambda_M ={}& -2\mathcal{C} + \mathcal{C}^2(0.2855 + 1.757t^2 + 1.834t^4) \nonumber\\
&- 15.07\,\mathcal{C}^3t^2 + \epsilon\bigl[8.537 - 46.41t^2 - 7.19t^4 \nonumber\\
&+ 131\,\mathcal{C}t^2 + (2.164 - 19.35t^2)\ln(a_0/100\,\MBH)\bigr], \label{eq:fitLMSM}\\
\ln\Lambda_\chi ={}& \ln\Lambda_M + \epsilon\bigl[1.403 - 0.9385t^2 \nonumber\\
&+ \mathcal{C}(-0.5067 + 4.891t^2)\bigr], \label{eq:fitLcSM}
\end{align}
and the nested forms with 4, 6, 7, 8, 9, 10 and 11 terms have the largest errors of $3.6\times10^{-3}$, $1.4\times10^{-3}$, $1.4\times10^{-3}$, $1.4\times10^{-3}$, $3.3\times10^{-4}$, $1.7\times10^{-4}$ and $6.5\times10^{-5}$. We fit by least squares weighted by $1/\epsilon$ over 46 backgrounds with $a_0\leq200\,\MBH$ and $\mathcal{C}\geq5\times10^{-4}$. The rms error in $\ln\Lambda_M$ is $0.13\,\epsilon$ and the largest error in $\ln(\Lambda_\chi/\Lambda_M)$ is $5\times10^{-5}$. With one spin of the $a_0\approx100\,\MBH$ ladders left out, the error on that spin stays below $0.28\,\epsilon$. The spins $\chi_{\rm BH}=0.3$ and $0.5$, left out of a separate calibration, are predicted to $8\times10^{-5}$. The $a_0\approx300\,\MBH$ backgrounds with solver errors below $10^{-6}$, which are not fitted, are reproduced to $1\times10^{-4}$. An error in these factors is degenerate with the mass and spin of the BH, so this accuracy is far beyond what a ringdown needs.

\subsection*{Remainders and Residuals}
The remainder $\omega/\wref-1=\epsilon\, G$ is fitted separately in each sector. We use the runs at $w_E=0.01$ and the finest $N_z$, with $\mathcal{C}\geq0.005$, $\chi_{\rm BH}\leq0.8$, $a_0\leq200\,\MBH$ and a numerical error of at most $10\%$ of the remainder. This leaves 30 points in each sector. The least squares use $\sigma^2=e^2+(0.01\,|G|)^2$, where $e^2$ is the sum of the squared changes with $w_E$ and $N_z$, and the $1\%$ floor stands for the radial truncation error.

At $\chi_{\rm BH}=0$, the axial-led remainder and its slope in the spin are known exactly. We solve the master equation of the slowly rotating limit on the static halo in Ref.~\cite{Fernandes_2025} with Hartle's frame dragging. The static mode and its slope in $J$ come from Chebyshev collocation on a complex radial contour and from first-order perturbation theory of the discrete problem. The contour is needed because the same collocation on the real axis does not converge for overtones. The slope of the remainder then follows with $\chiloc=\Omega_H/\kappa$ to first order in $J$. The code reproduces Leaver's Schwarzschild $(2,2,0)$ mode to $10^{-10}$, and the slope of the Kerr mode at zero spin to $5\times10^{-8}$, and its values of $G$ are converged to $10^{-6}$. We compute 30 halos with $\mathcal{C}=0.005$--$0.1$ and $a_0=60$--$200\,\MBH$. At fixed $\mathcal{C}$, the static $G$ is linear in $\MBH/a_0$ to $0.02\%$, while a linear dependence on $\ln a_0$ would leave errors of $0.4\%$, so we take $100\,\MBH/a_0-1$ as the variable for the scale. The values and slopes enter the axial-led least squares with $\sigma$ equal to $0.3\%$ and $3\%$ of themselves. The polar-led sector has no such anchors, because a one-dimensional polar code that carries the fluid displacement as an unknown does not converge for these halos.

\begin{figure*}[t]
\includegraphics[width=\textwidth]{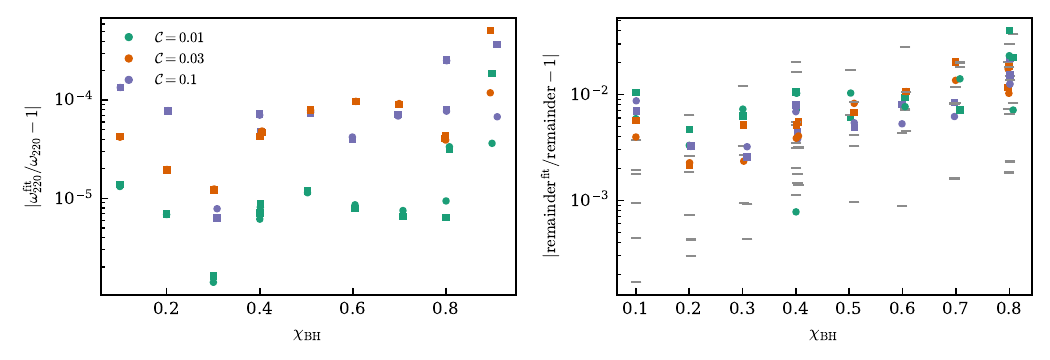}
\caption{Residuals of the fit at $a_0 \leq 200\,\MBH$, with circles for axial-led modes and squares for polar-led modes. The left panel gives the error in the whole frequency of Eq.~\eqref{eq:fitSM}. The right panel gives the error in the remainder, and the grey dashes are the numerical errors of the data.}
\label{fig:fit-residuals}
\end{figure*}

Among the forms with a reduced $\chi^2$ below one in both sectors, anchors included, we choose the one whose worst error on held-out data is smallest. The held-out tests leave out one spin, one of the two ladders away from $a_0\approx100\,\MBH$, or the spins $0.3$ and $0.5$. A polynomial in $t$ alone, up to cubic order, leaves the axial-led reduced $\chi^2$ near $10$. The form
\begin{align}
G={}&g_0+g_1t+g_2t^2+g_3t^3+\mathcal{C}\,(g_4+g_5t+g_6t^2)\nonumber\\
&+g_7\,(100\,\MBH/a_0-1)
\label{eq:fitGSM}
\end{align}
brings it to $0.45$ and $0.09$ in the axial-led and polar-led sectors, with a worst held-out error of $3\%$. The other forms that pass have worst held-out errors of $3.8\%$ or more. Table~\ref{tab:fit-tests} lists the tests and Fig.~\ref{fig:fit-residuals} shows the residuals.

\begin{table}[t]
\caption{Tests of Eq.~\eqref{eq:fitGSM}. The first rows give the error in $G$, and the last two give the error in the whole frequency of Eq.~\eqref{eq:fitSM}. The row for a ladder left out refits without one of the ladders at $a_0=60$--$95\,\MBH$ and predicts it. The rows for $\chi_{\rm BH}=0$ give the largest errors at the exact axial-led values and slopes, first with them in the fit and then without them.}
\label{tab:fit-tests}
\begin{ruledtabular}
\begin{tabular}{lll}
Test & Axial-led & Polar-led \\
\hline
Fit, rms & $0.8\%$ & $0.6\%$ \\
Fit, largest & $1.7\%$ & $2.2\%$ \\
Reduced $\chi^2$ & $0.45$ & $0.09$ \\
One spin left out, rms & $0.7\%$ & $0.5\%$ \\
One spin left out, largest & $1.5\%$ & $0.9\%$ \\
Ladder at $a_0\leq95\,\MBH$ left out, largest & $2.5\%$ & $3.0\%$ \\
Spins $0.3$ and $0.5$ held out, largest & $1.3\%$ & $0.6\%$ \\
Values at $\chi_{\rm BH}=0$, largest & $0.35\%$ & -- \\
Slopes at $\chi_{\rm BH}=0$, largest & $7\%$ & -- \\
Values at $\chi_{\rm BH}=0$, not fitted & $1.7\%$ & -- \\
Slopes at $\chi_{\rm BH}=0$, not fitted & $14\%$ & -- \\
Whole frequency, median & $4.2\times10^{-5}$ & $4.2\times10^{-5}$ \\
Whole frequency, largest & $2.5\times10^{-4}$ & $5.2\times10^{-4}$ \\
\end{tabular}
\end{ruledtabular}
\end{table}

At $t=0$, $\mathcal{C}=0$ and $a_0=100\,\MBH$ the fit gives $G=0.785+0.551i$, against the static axial-led value $k\,\dLR/\epsilon=0.784+0.549i$. Its slope in the spin at $\chi_{\rm BH}=0$ and $\mathcal{C}=0.01$ is $-0.145-0.594i$, against the exact $-0.149-0.595i$. The difference between the sectors, which measures the breaking of isospectrality, keeps a magnitude of $0.24$--$0.25$ between $\chi_{\rm BH}=0$ and $0.8$ as $\mathcal{C}\to0$.

The total of Eq.~\eqref{eq:fitSM} holds for $\chi_{\rm BH}\leq0.9$, $\mathcal{C}\leq0.1$ and $a_0\approx60$--$150\,\MBH$. Above $\chi_{\rm BH}=0.8$, the remainder is not resolved, since five of the six points at $\chi_{\rm BH}\approx0.9$ have numerical errors above $10\%$. The axial-led point at $\mathcal{C}=0.1$ is resolved and lies $5\%$ from the extrapolated fit. Below $\mathcal{C}=0.005$ the numerical errors dominate the data, and the fit continues the linear scaling in $\epsilon$ that Fig.~3 of the Letter shows over four decades in $\Mh$.

The ladders at $a_0\approx300\,\MBH$ do not test the remainder. At $N_x=200$ their solver errors reach $10^{-4}$ at $\chi_{\rm BH}=0.8$, and their remainders lie far from the fit and change erratically with $\mathcal{C}$. For instance $G=0.94+0.61i$ against $0.71+0.39i$ from the fit in the axial-led sector at $\chi_{\rm BH}=0.4$ and $\mathcal{C}=0.1$. The radial truncation noise grows with $\Mh$ while the remainder falls as $1/a_0$ at fixed $\mathcal{C}$, so we attribute this to the radial resolution. Their $a_0/r_H$ of $655$ and $1000$ lies far above the $333$ that already required $N_x=260$ at $\chi_{\rm BH}=0.8$. Beyond $150\,\MBH,$ the dependence of $G$ on $a_0$ is therefore fixed only at $\chi_{\rm BH}=0$, by the exact values up to $200\,\MBH$, and is an extrapolation at higher spin.

The observability analysis of the Letter needs more than one mode, since the mass and spin of a Kerr fit absorb any single frequency. The solver treats every $(\ell,m,n)$ in the same way. Only the azimuthal number $m$ of the basis and the starting frequency change. The Kerr reference frequencies of the $(3,3,0)$ and $(2,2,1)$ modes, which seed the iteration, come from Leaver's method, and the reference mode $\wref$ is again computed on the Kerr background of spin $\chiloc$ with the same code. We compute the $(3,3,0)$ mode on the two undepleted ladders, at three halo masses in the linear regime, $\Mh\approx1$, $0.3$ and $0.1\,\MBH$, in both parity sectors, and the $(2,2,1)$ mode on the ladders described below.
At $\Mh\approx1\,\MBH$ the $(3,3,0)$ remainder is converged to better than $10^{-6}$ in both $N_z$ and $w_E$, below $1\%$ of its value. Table~\ref{tab:k330} compares it with the $(2,2,0)$ mode on the same halos. The $(3,3,0)$ mode responds less to the halo, by $15$--$30\%$, and most of the difference is in its damping, which is what a test of the consistency of the two modes can measure.

\begin{table}[t]
\caption{The coefficient $k = (\omega/\wref-1)/\dLR$ of the $(2,2,0)$ and $(3,3,0)$ modes on the undepleted ladders, at $\Mh=0.92\,\MBH$ for $\chi_{\rm BH}=0.4$ and $\Mh=0.63\,\MBH$ for $\chi_{\rm BH}=0.8$, with $N_z=48$ and $w_E=0.01$.}
\label{tab:k330}
\begin{ruledtabular}
\begin{tabular}{llll}
$\chi_{\rm BH}$, sector & $k_{220}$ & $k_{330}$ & $k_{330}/k_{220}$ \\
\hline
$0.4$, axial & $0.767+0.388i$ & $0.679+0.242i$ & $0.83-0.10i$ \\
$0.4$, polar & $0.923+0.563i$ & $0.772+0.266i$ & $0.74-0.16i$ \\
$0.8$, axial & $0.841+0.320i$ & $0.755+0.196i$ & $0.86-0.10i$ \\
$0.8$, polar & $1.014+0.641i$ & $0.863+0.226i$ & $0.71-0.23i$ \\
\end{tabular}
\end{ruledtabular}
\end{table}

The $(3,3,0)$ coefficient is in its linear regime. Over a decade in halo mass, from $\Mh=0.09$ to $0.92\,\MBH$ at $\chi_{\rm BH}=0.4$ and from $0.06$ to $0.63\,\MBH$ at $\chi_{\rm BH}=0.8$, it changes by at most $2\%$ in both sectors. The overtone $(2,2,1)$ needs two changes to the solver. On Kerr it agrees with Leaver's method to $10^{-10}$, but on the halos the polar-led iteration first left the overtone, and on the closed-form static halo the axial-led overtone moved by $4$--$26\%$ with $N_z$. The first change concerns large radii. The halo's scale requires a stretched radial map, and with it the outgoing condition, which rests on regularity alone, separates the strongly damped overtone poorly from the incoming solution. We therefore rotate the outer part of the radial coordinate into the upper half-plane, to an argument of $0.9$, where the incoming solution grows, and regularity excludes it. On this contour the solver reproduces the Kerr overtone at $\chi=0.4$ to $4\times10^{-7}$ at $N_z=48$. The second change concerns the horizon. A basis in the quasi-isotropic radius resolves the unwanted horizon branch, which behaves as $(r-r_+)^{|{\rm Im}\,\omega|/\kappa}$, too well, so the overtone is only weakly pinned. Even without fluid unknowns,s the smallest singular value of the axial operator then changes by only $10^{-9}$ per unit relative change of the frequency at $N_z=56$, and the error grows with $N_z$. The areal variable $u=r_+/r$ pins the overtone about twenty times more strongly. With it, the full solver reproduces the axial-led overtone of the static halo with $\Mh=\MBH$ to $0.43\%$ and $0.46\%$ at $N_z=48$ and $56$.

With these changes, the axial-led overtone converges on the rotating halos for $\mathcal{C}\leq0.03$ and $\chi_{\rm BH}\leq0.6$. Between $N_z=48$ and $56$ it changes by $0.3$--$1.4\%$, and its $G=(\omega/\wref-1)/\epsilon$ agrees between the two compactnesses and the two scales to $1$--$2\%$. At $\chi_{\rm BH}=0.05$ and $0.1$ on the family of the static halo it reproduces the exact first-order term in the spin, $G_0+\chi_{\rm BH}G_1$, to $0.5\%$ and $1.0\%$, and the slope extrapolated to $\chi_{\rm BH}=0$ agrees with the exact one to $1.2\%$. Above $\chi_{\rm BH}=0.6$, the overtone is not reliable. At $\chi_{\rm BH}=0.7$ the two compactnesses disagree by $20\%$ although each changes by only $4\%$ with $N_z$, and at $0.8$ the changes reach $7$--$23\%$. For $\mathcal{C}=0.1$ the overtone is resolved only at $\chi_{\rm BH}=0.1$, and from $0.2$ on it drifts by $20\%$ or more, or the iteration does not converge. The polar-led overtone does not converge on the rotating halos.

What limits the heavy halos and the polar-led sector is the fluid. Far from the hole, the conservation equations fade with the density, and the gradient-type angular displacement is then almost free. For $\mathcal{C}=0.1$ at $\chi_{\rm BH}=0.4,$ the near-null direction of the operator, with a singular value of $8\times10^{-12}$, is $98\%$ of this displacement at the outermost nodes. It couples to the metric in proportion to the halo mass, so for heavy halos it flattens the residual that the iteration minimises. A relative change of $10^{-3}$ in the frequency raises that residual by $1\%$ for $\mathcal{C}=0.1$, against a factor of $20$ for $\mathcal{C}=0.01$. Weighting the fluid unknowns by the density reduces the drift but does not remove it.

\begin{table}[t]
\caption{Coefficients of Eq.~\eqref{eq:fitG221} for the axial-led $(2,2,1)$ mode, with $A=100\,\MBH/a_0-1$, and tests of the fit. The held-out tests leave out one spin, the undepleted ladder at $a_0\approx92\,\MBH$, or the spins $0.3$ and $0.5$. The last rows give the largest errors at the exact static values and slopes, which are in the fit.}
\label{tab:fit221}
\begin{ruledtabular}
\begin{tabular}{lll}
 & Term & Value \\
\hline
$g_0$ & $1$ & $-0.179 + 0.942i$ \\
$g_1$ & $t$ & $2.016 - 1.663i$ \\
$g_2$ & $t^2$ & $-3.052 + 3.167i$ \\
$g_3$ & $t^3$ & $2.147 - 3.038i$ \\
$g_4$ & $\mathcal{C}$ & $0.032 - 0.388i$ \\
$g_5$ & $\mathcal{C}\,t$ & $-3.873 + 3.469i$ \\
$g_6$ & $\mathcal{C}\,t^2$ & $7.636 - 5.228i$ \\
$g_7$ & $A$ & $0.043 - 0.017i$ \\
$g_8$ & $A\,t$ & $-0.218 - 0.023i$ \\
\hline
\multicolumn{2}{l}{Fit, rms and largest} & $0.54\%$, $0.79\%$ \\
\multicolumn{2}{l}{Reduced $\chi^2$} & $0.09$ \\
\multicolumn{2}{l}{One spin left out, rms and largest} & $0.66\%$, $1.07\%$ \\
\multicolumn{2}{l}{Undepleted ladder left out} & $0.24\%$ \\
\multicolumn{2}{l}{Spins $0.3$ and $0.5$ held out} & $0.98\%$ \\
\multicolumn{2}{l}{Values and slopes at $\chi_{\rm BH}=0$} & $0.41\%$, $2.1\%$ \\
\end{tabular}
\end{ruledtabular}
\end{table}

The static limit can be computed exactly. We integrate the axial perturbation equation of the static halo of Ref.~\cite{Fernandes_2025} directly on a complex contour, starting from a Frobenius expansion at the horizon. This reproduces Leaver's Schwarzschild overtone to $5\times10^{-13}$, and the result does not depend on the contour to seven digits. For $\Mh=\MBH$ and $a_0=100.4\,\MBH$, the remainder $\omega/\wref-1$ divided by $\epsilon=\Mh\MBH/a_0^2$ is $-0.179+0.938i$ for the overtone and $0.782+0.549i$ for the fundamental mode, and the overtone's value is linear in the halo mass to $0.4\%$. Between $a_0=40$ and $400\,\MBH$ it moves from $-0.114+0.907i$ to $-0.214+0.951i$. The halo therefore shifts the overtone at the same order $\epsilon$ as the fundamental mode and by a similar amount. Beyond the redshift,t it lowers the damping rate of the overtone by $1.37\epsilon$ of itself and raises its frequency by $0.56\epsilon$, against $1.52\epsilon$ and $0.91\epsilon$ for the fundamental mode. For the polar-led overtone of the closed-form static halo, the spectral solver on the contour settles near $-0.27+1.20i$ at $N_z=56$ and $64$, which we could not check independently.
\begin{figure*}[t]
\includegraphics[width=\textwidth]{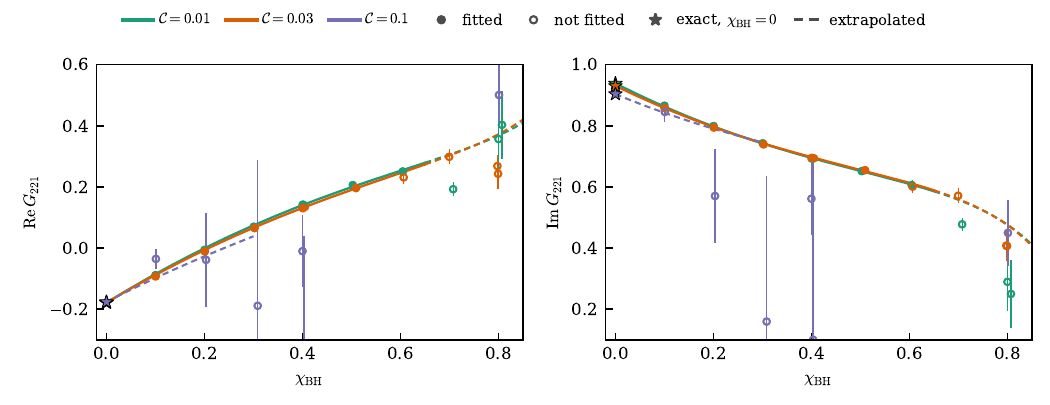}
\caption{The axial-led remainder $G_{221}=(\omega/\wref-1)/\epsilon$ of the $(2,2,1)$ mode against the spin of the BH, for $\mathcal{C}=0.01$, $0.03$ and $0.1$. Filled circles enter the fit and open circles do not. The error bars are the changes between the two finest $N_z$ values. The lines are Eq.~\eqref{eq:fitG221} at $a_0=100\,\MBH$, dashed where it extrapolates, and the stars are the exact static values. The heavy-halo runs at $\chi_{\rm BH}=0.5$--$0.8$ on the ladder at $a_0\approx100\,\MBH$, where the iteration does not converge, are not shown, and some other heavy-halo points lie outside the frame.}
\label{fig:fit221}
\end{figure*}

We fit the converged axial-led overtones in the same way as the fundamental mode. The factors $\Lambda_M$ and $\Lambda_\chi$ describe the background and are those of Eq.~\eqref{eq:fitSM}, with the Kerr overtone in place of the fundamental mode, so only the remainder $\epsilon\, G_{221}$ is new. We use the 13 points with $\mathcal{C}\leq0.03$, $\chi_{\rm BH}\leq0.6$ and a change of at most $2\%$ between the two finest $N_z$, together with the exact static values and slopes of 30 halos with $\mathcal{C}=0.005$--$0.1$ and $a_0=60$--$200\,\MBH$, weighted as for the fundamental mode. The selection rule of the fundamental mode chooses
\begin{align}
G_{221}={}&g_0+g_1t+g_2t^2+g_3t^3+\mathcal{C}\,(g_4+g_5t+g_6t^2)\nonumber\\
&+(g_7+g_8t)\,(100\,\MBH/a_0-1),
\label{eq:fitG221}
\end{align}
with the coefficients of Table~\ref{tab:fit221}. It reproduces the points to $0.54\%$ rms and $0.79\%$ at most, with a reduced $\chi^2$ of $0.09$, and its worst error on held-out data is $1.1\%$. Table~\ref{tab:fit221} also lists the tests, and Fig.~\ref{fig:fit221} compares the fit with every computed overtone. The anchors are essential. Without them, the points, which cover two compactnesses and essentially one scale, leave the dependence on $\mathcal{C}$ and $a_0$ undetermined. With them, the fit gives $G_{221}=-0.179+0.938i$ at $\chi_{\rm BH}=0$, $\mathcal{C}=0.01$ and $a_0=100\,\MBH$, within $0.03\%$ of the exact value, and a slope in the spin within $0.4\%$ of the exact one. At $\mathcal{C}=0.1$ and $\chi_{\rm BH}=0.1$ it lies within $0.7\%$ of the exact first-order term, while the computed overtone there, which changes by $4\%$ with $N_z$, lies $7\%$ away. The fit holds for $\chi_{\rm BH}\leq0.6$ and $\mathcal{C}\leq0.03$ at $a_0\approx90$--$100\,\MBH$, and at $\chi_{\rm BH}=0$ for $\mathcal{C}\leq0.1$ and $a_0=60$--$200\,\MBH$. Beyond these ranges, it is an extrapolation, which the computed overtones at $\chi_{\rm BH}=0.7$ and $0.8$ can neither confirm nor rule out.

\subsection*{Light-ring-density scaling and numerical uncertainties}

We examine the dependence of the residual fractional
frequency shift on the dimensionless halo density
$\dLR$, defined in the main text.
For the $(2,2,0)$ mode, we find
\begin{equation}
\frac{\omega_{220}}{\wref}-1
\simeq k\,\dLR,
\end{equation}
where $k$ depends on the black-hole spin and
perturbation sector.
The logarithmic slopes of the residual frequency
shift as a function of $\dLR$ lie between
$1.00$ and $1.02$ over four orders of magnitude
in halo mass.

The fitted complex coefficients $k$ are given
in Table~\ref{tab:kLR}.
The coefficients are determined in the regime
$0.05<\Mh/\MBH<1$, where their variation
within each spin and parity sector is
approximately $0.06$ or less.

\begin{table}[t]
\caption{Fitted coefficients $k$ for the
$(2,2,0)$ mode in the relation
$\omega_{220}/\wref-1\simeq k\dLR$.}
\label{tab:kLR}
\begin{ruledtabular}
\begin{tabular}{ccc}
Sector & $\chi_{\rm BH}$ & $k$ \\
\hline
Axial-led & $0$   & $0.52+0.37i$ \\
Axial-led & $0.4$ & $0.79+0.39i$ \\
Axial-led & $0.8$ & $0.84+0.31i$ \\
Polar-led & $0.4$ & $0.93+0.56i$ \\
Polar-led & $0.8$ & $1.00+0.61i$ \\
\end{tabular}
\end{ruledtabular}
\end{table}

The magnitude of $k$ increases between
$\chi_{\rm BH}=0$ and $0.4$ in the axial-led
sector, with a smaller change between
$\chi_{\rm BH}=0.4$ and $0.8$.
This partly compensates for the decrease in
$\dLR$ as the prograde light ring moves
inward with increasing spin.
Consequently, the magnitude of the axial-led
residual per unit $\Mh\MBH/a_0^2$ decreases
from approximately $0.96$ at
$\chi_{\rm BH}=0$ to $0.59$ at
$\chi_{\rm BH}=0.8$.

The axial-led and polar-led coefficients differ
at finite spin, indicating a splitting between
the two perturbation sectors.
The estimated numerical uncertainties are at
most $4\%$ of the residual for
$\Mh\gtrsim0.5\,\MBH$, increasing to
approximately $20\%$ for
$\Mh\approx0.1\,\MBH$.
For the polar-led modes, changing the tangential
pressure closure modifies the residual by
$11$--$38\%$ in the tested configurations.
This additional model dependence is associated
with the treatment of the near-horizon region,
where the uncapped prescription
$c_i^2=p_i/\varepsilon$ can exceed unity.

\section*{Observability Forecast}
A single mode is absorbed by the mass and spin of a Kerr fit, so the halo can be detected only through the mismatch between modes. For the Fisher forecast quoted in the Letter, we write each mode, to first order in the halo, as
\begin{equation}
M\omega_{\ell mn}=\omega^{\rm Kerr}_{\ell mn}(\chi)\left[1+g_{\ell mn}\,\epsilon\right],\qquad \epsilon=\frac{\Mh\MBH}{a_0^2},
\end{equation}
with $g_{\ell mn}$ the remainder per unit $\epsilon$ measured on the ladders. The redshift and the spin renormalisation are left out, because a change of $M$ and $\chi$ absorbs them exactly. The signal is the sum of the $(2,2,0)$ and $(3,3,0)$ ringdowns in the convention of Refs.~\cite{Flanagan_Hughes_1998, Berti_2006}, with amplitude ratio $A_{330}/A_{220}=0.2$, and the Fisher matrix is computed over $\ln M$, $\chi$, $\epsilon$ and an amplitude and phase for each mode, with the amplitudes normalised to a given ringdown signal-to-noise ratio $\rho$. The error on $\epsilon$ is then $K/\rho$. For the polar-led modes we find $K=6.4$--$8.4$ at $\chi_{\rm BH}=0.4$ and $7.2$--$9.8$ at $0.8$, where the range covers the noise curves of CE~\cite{Reitze_2019, Evans_2021} and the Einstein Telescope~\cite{Punturo_2010} for detector-frame masses of $60$ to $600\,M_\odot$ and that of LISA~\cite{Robson_2019} at $10^6\,M_\odot$. The noise curve shifts the signal-to-noise ratio between the two modes, which is why $K$ depends on it at fixed $\rho$. For the axial-led modes, $K=12$--$17$ at $\chi_{\rm BH}=0.4$, and $K=105$--$139$ at $0.8$, where the mismatch between the two modes is almost exactly a change of spin. A $3\sigma$ detection needs $\epsilon>3K/\rho$, which for a halo of scale $a_0$ is a compactness $\mathcal{C}>3K a_0/(\rho\MBH)$.

\subsection*{Parameter Estimation}
For Fig.~4 of the Letter, we inject the ringdown of the halo of Fig.~1(a) into noise-free data and recover it with nested sampling. The halo has $\chi_{\rm BH}=0.801$, $\Mh=7.66\,\MBH$ and $a_0=75.8\,\MBH$, so $\epsilon=1.33\times10^{-3}$. Its local Kerr BH has $\chiloc=0.658$ and a redshifted mass of $1.220\,\MBH$, and we inject the $(2,2,0)$ and $(3,3,0)$ modes of that BH shifted by $g_{\ell mn}\epsilon$, with the polar-led coefficients at $\chi_{\rm BH}=0.8$ and $A_{330}/A_{220}=0.2$. We consider two sources. A GW250114-like remnant in CE, with a detector-frame mass of $69\, M_\odot$, has a ringdown signal-to-noise ratio of about $100$, and a $10^6\, M_\odot$ merger at $z=1$ in LISA has about $1000$. We scale the amplitudes to exactly these values. The likelihood is the Gaussian likelihood of the noise curve. We recover the data with plain Kerr and with the halo model, whose parameters are the mass, the spin, $\epsilon$, and an amplitude and a phase for each mode. The priors are uniform in the mass between $0.6$ and $1.6$ times the injected value, in the spin between $0$ and $0.99$, in $\epsilon$ between $0$ and $0.2$, in the logarithm of each amplitude within a factor of $e^3$ of the injected values, and in the phases. We sample with dynesty~\cite{Speagle_2020} through bilby~\cite{Ashton_2019}, with $1000$ live points and a stopping criterion of $0.1$ in the logarithm of the evidence. Each run takes $3$--$6\times10^6$ likelihood evaluations and $20$--$40$ minutes on one core. The Kerr frequencies come from a cubic spline through 400 solutions of Leaver's method, accurate to $10^{-10}$, because solving Leaver's equation at every evaluation is too slow for a sampler.

Table~\ref{tab:pe} lists the results. The Kerr fits recover the local BH, with errors that agree with the Fisher estimate. The true BH lies $8$--$13\sigma$ from it for CE and $70$--$130\sigma$ for LISA. In the halo, the posterior stretches along the direction in which $\epsilon$ trades off against the mass and the spin. It is narrower than the Fisher ellipse, because the physical prior $\epsilon\geq0$ removes half of that direction. The data favour Kerr in both cases, and $\epsilon$ is bounded only from above. For CE, the posterior of $\epsilon$ follows its prior, so the upper limit of $0.16$ reflects the prior range rather than the data.

\begin{table}[t]
\caption{Injection and recovery for the halo of Fig.~1(a). Medians with $90\%$ intervals, the $95\%$ upper limit on $\epsilon$, and the logarithm of the evidence. The injection is the local BH, $M/\MBH=1.220$ and $\chi=0.658$, with $\epsilon=1.33\times10^{-3}$. The true BH has $M/\MBH=1$ and $\chi_{\rm BH}=0.801$.}
\label{tab:pe}
\begin{ruledtabular}
\begin{tabular}{lllll}
run & $M/\MBH$ & $\chi$ & $\epsilon_{95}$ & $\ln Z$ \\
\hline
CE, Kerr & $1.220^{+0.029}_{-0.029}$ & $0.660^{+0.029}_{-0.031}$ & & $-26.1$ \\
CE, halo & $1.143^{+0.072}_{-0.084}$ & $0.48^{+0.16}_{-0.30}$ & $0.16$ & $-26.7$ \\
LISA, Kerr & $1.2213^{+0.0028}_{-0.0029}$ & $0.6607^{+0.0031}_{-0.0031}$ & & $-39.7$ \\
LISA, halo & $1.212^{+0.009}_{-0.015}$ & $0.643^{+0.016}_{-0.030}$ & $0.020$ & $-42.7$ \\
\end{tabular}
\end{ruledtabular}
\end{table}

\subsection*{Ringdown and an independent spin}
With $\Lambda=e^{2\Phi}$, the square of the redshift factor of the halo's potential at the BH, the local Kerr BH has mass $\MBH/\Lambda$ and spin $\chiloc=\Lambda\chi_{\rm BH}$. Along our ladders these relations hold to a few $\times10^{-3}$, and $\Lambda\approx1-2\mathcal{C}$ for $\mathcal{C}\ll1$, falling to $1-1.77\,\mathcal{C}$ at $\mathcal{C}=0.1$. We convert $\Lambda$ to $\mathcal{C}$ with the local BHs of the $\chi_{\rm BH}=0.8$ ladder. A spin measured independently of the ringdown therefore turns the ringdown's precise $\chiloc$ into a measurement of $\Lambda$.

For the halo of Fig.~1(b) of the Letter, with $\chi_{\rm BH}=0.872$ and $\mathcal{C}=0.101$, we inject the ringdown of its local BH, $\chiloc=0.714$ and mass $1.223\,\MBH$, shifted by the halo with $\epsilon=9.95\times10^{-4}$. The coefficients $g_{\ell mn}$ at $\chi_{\rm BH}=0.87$ are not available, so we use those at $0.8$, which affects only the small shift. We recover it with Kerr in CE at $\rho=100$ and in LISA at $\rho=1000$, as above. We then draw $4\times10^5$ samples of $\chiloc$ from the ringdown posterior and of the spin from a second measurement, and form $\Lambda=\chiloc/\chi$, which corresponds to flat priors on both spins. For the X-ray reflection spin we use the posteriors of Ref.~\cite{Lui_2026_Masquerade} for this halo at inclinations of $10^\circ$, $50^\circ$ and $80^\circ$, represented by a split normal distribution through their $16$th, $50$th and $84$th percentiles and restricted to $0<\chi<0.998$, and we take them naively as measurements of $\chi_{\rm BH}$. For comparison, we also use an unbiased Gaussian measurement of $\chi_{\rm BH}$ with an error of $0.01$, $0.03$ and $0.1$. Table~\ref{tab:em} lists the results. CE and LISA give nearly the same ranges, because the spin measurement dominates the error.

\begin{table}[t]
\caption{$\Lambda$ and $\mathcal{C}$ from the LISA ringdown of the halo of Fig.~1(b) combined with a second spin measurement, with medians and $90\%$ ranges. The truth is $\Lambda=0.819$ and $\mathcal{C}=0.101$. The significance is that of $\Lambda<1$, a lower bound where no sample has $\Lambda\geq1$, and negative where the data prefer $\Lambda>1$, which no halo can produce. $\mathcal{C}$ is computed from the samples with $\Lambda\leq1$.}
\label{tab:em}
\begin{ruledtabular}
\begin{tabular}{llll}
spin & $\Lambda$ & significance & $\mathcal{C}$ \\
\hline
X-ray, $10^\circ$ & $1.44^{+1.63}_{-0.61}$ & $-1.0\sigma$ & $0.063^{+0.084}_{-0.058}$ \\
X-ray, $50^\circ$ & $0.746^{+0.040}_{-0.024}$ & $>4.6\sigma$ & $0.146^{+0.014}_{-0.024}$ \\
X-ray, $80^\circ$ & $0.844^{+0.198}_{-0.101}$ & $1.4\sigma$ & $0.093^{+0.055}_{-0.076}$ \\
unbiased, $\pm0.01$ & $0.821^{+0.016}_{-0.015}$ & $>4.6\sigma$ & $0.101^{+0.009}_{-0.009}$ \\
unbiased, $\pm0.03$ & $0.821^{+0.049}_{-0.044}$ & $>4.6\sigma$ & $0.101^{+0.026}_{-0.029}$ \\
unbiased, $\pm0.1$ & $0.834^{+0.186}_{-0.100}$ & $1.5\sigma$ & $0.098^{+0.056}_{-0.079}$ \\
\end{tabular}
\end{ruledtabular}
\end{table}
\begin{figure*}[t]
\includegraphics[width=\textwidth]{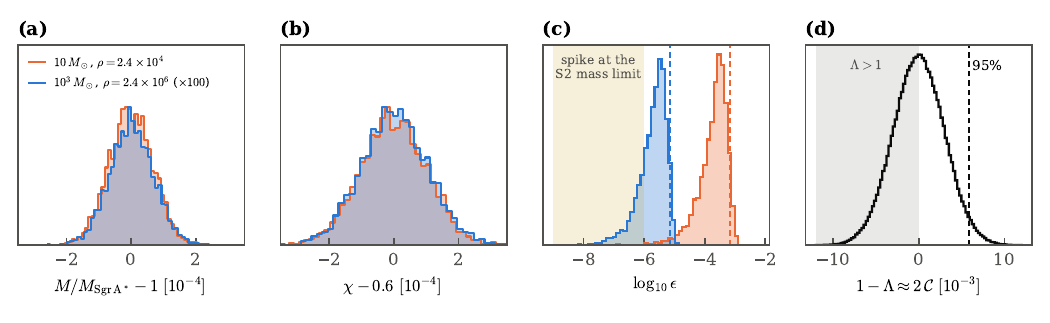}
\caption{A plunge into Sgr~A*, for a $10\,M_\odot$ BH at $\rho = 2.4\times10^4$ (orange) and a $10^3\,M_\odot$ one at $\rho = 2.4\times10^6$ (blue), seen by LISA, with spin $0.6$ and no matter at the LR. (a) The mass and (b) the spin from the Kerr fits, normalised to their peaks. The blue posteriors are $100$ times narrower and are drawn $100$ times wider. (c) The LR matter $\epsilon$ from the fits with the halo, with the $95\%$ upper limits (dashed). The shaded range is what a spike consistent with the mass inside the orbit of S2 would reach if the LR were filled. (d) The redshift $1 - \Lambda \approx 2\mathcal{C}$ from the ringdown mass and a dynamical mass known to $0.3\%$, the same for both plunges. No halo can produce $\Lambda > 1$ (grey).}
\label{fig:sgra}
\end{figure*}
\section*{Astrophysical Case Studies}
\subsection*{Plunges into Sgr A*.}
A compact object that plunges into Sgr~A* excites its ringdown at $3.7$\,mHz, with a damping time of about $4$ minutes, in the band of LISA. Scaling the ringdown amplitude by the mass ratio, as for comparable masses, a $10\, M_\odot$ BH gives $\rho \approx 2.4\times10^4$ and a $10^3\, M_\odot$ one $\rho \approx 2.4\times10^6$, an order-of-magnitude estimate. We inject such ringdowns, for a spin of $0.6$ and no matter at the LR, and recover them as in Fig.~\ref{fig:reach} (Fig.~\ref{fig:sgra}). The Kerr fits measure the mass of Sgr~A* to $7\times10^{-5}$ and $7\times10^{-7}$, and its spin to $10^{-4}$ and $10^{-6}$. The fits with a halo bound the LR matter by $\epsilon < 7\times10^{-4}$ and $7\times10^{-6}$ at $95\%$, and the Bayes factors favour Kerr by $\ln B = 2.5$ and $2.2$. Collisionless DM cannot reach the LR, because bound orbits do not extend inside the marginally bound orbit, which lies outside the LR at every spin. Even if it could, a spike that respects the limit on the mass inside the orbit of S2~\cite{GRAVITY_2020, GRAVITY_2022} would give $\epsilon \lesssim 10^{-6}$. The ringdown mass, combined with the dynamical mass from stellar orbits, known to $0.3\%$~\cite{GRAVITY_2022}, bounds the redshift by $1 - \Lambda < 5.9\times10^{-3}$, or $\mathcal{C} < 2.9\times10^{-3}$, a limit set entirely by the dynamical mass, while DM at the Galactic Centre is expected at $\mathcal{C} \sim 10^{-6}$. At $\rho \gtrsim 10^6$, the ringdown model itself would also have to be accurate to $10^{-6}$.

We inject the ringdown of Sgr~A*, with a detector-frame mass of $4.30\times10^6\, M_\odot$ and a spin of $0.6$, at the signal-to-noise ratios estimated for the plunge of a $10\, M_\odot$ and a $10^3\, M_\odot$ BH, $2.4\times10^4$ and $2.4\times10^6$. The amplitude is scaled by the mass ratio as for comparable masses, which makes these values order-of-magnitude estimates. No halo is injected, since collisionless dark matter does not reach the LR. The posteriors are so narrow that we use narrower priors, uniform in the mass within $\pm1\%$ and $\pm0.1\%$, in the spin within $\pm0.05$ and $\pm0.005$, and in $\epsilon$ up to $5\times10^{-3}$ and $5\times10^{-5}$, still hundreds of posterior widths wide, with the other settings as above. Table~\ref{tab:sgra} lists the results. For the redshift, we combine the ringdown mass with a Gaussian dynamical mass of relative error $0.3\%$, the precision of the mass from stellar orbits~\cite{GRAVITY_2022}, through $\Lambda=M_{\rm dyn}/M_{\rm fit}$, which assumes that the halo's mass inside the stellar orbits is negligible.

\begin{table}[t]
\caption{Plunges into Sgr~A*. The standard deviations of the mass and spin from the Kerr fits, the $95\%$ upper limit on $\epsilon$ from the fits with the halo, the logarithm of the Bayes factor of Kerr over the halo model, and the $95\%$ limit on $\mathcal{C}$ from the ringdown mass and a $0.3\%$ dynamical mass.}
\label{tab:sgra}
\begin{ruledtabular}
\begin{tabular}{llllll}
plunge & $\sigma_M/M$ & $\sigma_\chi$ & $\epsilon_{95}$ & $\ln B$ & $\mathcal{C}_{95}$ \\
\hline
$10\,M_\odot$ & $6.7\times10^{-5}$ & $1.0\times10^{-4}$ & $7.0\times10^{-4}$ & $2.5$ & $2.9\times10^{-3}$ \\
$10^3\,M_\odot$ & $6.8\times10^{-7}$ & $1.0\times10^{-6}$ & $7.0\times10^{-6}$ & $2.2$ & $2.9\times10^{-3}$ \\
\end{tabular}
\end{ruledtabular}
\end{table}
\subsection*{Envelopes of little red dots}
We estimate what the envelope of a little red dot does to a ringdown. The redshift of the modes is $1-\Lambda\approx2\int dm/r$ over the envelope, which is its compactness $M_*/R_*$ times a structure factor of order a few. The late-stage quasi-stars of Ref.~\cite{Begelman_Dexter_2026} have photospheric radii $R_*\approx6\times10^{16}\,(M_*/10^6\,M_\odot)^{3/5}$\,cm for their fiducial parameters, so $M_*/R_*\approx2.5\times10^{-6}$ for a total mass of $10^6\,M_\odot$ and $6\times10^{-6}$ for $10^7\,M_\odot$. A polytrope of index three, a centrally concentrated limit, has a central potential of $4.4\,M_*/R_*$, which still gives $1-\Lambda\lesssim10^{-4}$. For the density at the LR we take spherical inflow at the free-fall speed, $\varepsilon=\dot M/(4\pi R^2 v)$, with the Eddington rate defined for a radiative efficiency of $0.1$. At the LR of a static BH, $R=3\MBH$, this gives $\dLR\approx4\times10^{-15}\,(\dot M/\dot M_{\rm Edd})(\MBH/10^6\,M_\odot)$, which is $4\times10^{-13}$ for a BH of $10^6\,M_\odot$ accreting at a hundred times the Eddington rate. Both numbers are scalings rather than computed spacetimes, but they lie many orders of magnitude below what a ringdown can resolve.
\end{document}